\documentclass[%
 reprint,
 amsmath,amssymb,
 aps,
 prl,
longbibliography
]{revtex4-2}

\usepackage{graphicx}% Include figure files
\usepackage{dcolumn}% Align table columns on decimal point
\usepackage{bm}% bold math
\usepackage[utf8]{inputenc}
\usepackage[T1]{fontenc}
\usepackage{etoolbox}
\usepackage{physics}
\usepackage{appendix}
\usepackage{color}
\usepackage{booktabs}
\usepackage{amsmath}
\usepackage{float}
\usepackage{xspace}

\makeatletter
\def\@email#1#2{%
 \endgroup
 \patchcmd{\titleblock@produce}
  {\frontmatter@RRAPformat}
  {\frontmatter@RRAPformat{\produce@RRAP{$\dagger$#1\href{mailto:#2}{#2}}}\frontmatter@RRAPformat}
  {}{}
}%
\makeatother

\newcommand{\Xst}{\ensuremath{\tilde{X}\,{}^2\Pi}\xspace}
\newcommand{\Ast}{\ensuremath{\tilde{A}\,{}^2\Sigma^{+}}\xspace}
\newcommand{\Bst}{\ensuremath{\tilde{B}\,{}^2\Pi}\xspace}
\newcommand{\Cvst}{\ensuremath{\tilde{C}\,{}^2\Sigma^{+}}\xspace}
\newcommand{\Cst}{\ensuremath{\mathrm{C}_{1s}^{-1}}\xspace}
\newcommand{\Nst}{\ensuremath{\mathrm{N}_{1s}^{-1}}\xspace}

\graphicspath{
	{figures/}
}

\begin{document}

\title{Vibrationally Resolved Attosecond Transient\\ Absorption Spectroscopy of Polyatomic Molecules}%

\author{Karl Hauser}
\affiliation{Department of Physics, University of Arizona, Tucson, Arizona 85721, USA}

\author{Nikolay V. Golubev$^\dagger$}
\email{ngolubev@arizona.edu}
\affiliation{Department of Physics, University of Arizona, Tucson, Arizona 85721, USA}

\date{\today}

\begin{abstract}
Attosecond transient absorption spectroscopy (ATAS) is a powerful tool for observing ultrafast quantum dynamics in matter. Here, we develop a general spectral formulation of ATAS for polyatomic molecules that treats electronic and vibrational degrees of freedom on equal footing across all electronic states involved. Applying this framework to investigate the charge migration in the cyanogen chloride cation, we demonstrate that the possibility to observe the electronic and vibrational dynamics in the system depends critically on the properties of the final states involved in the absorption process. We thus establish an accurate and efficient approach for simulating and interpreting ATAS signals, providing new insights into how molecular vibrations shape the spectroscopic signatures of electronic coherences and advancing our understanding of coupled electron-nuclear dynamics in molecules.
\end{abstract}

\pacs{Valid PACS appear here}
\maketitle

Advances in the generation of attosecond light pulses, pioneered by high-harmonic generation (HHG)~\cite{ferray1988,antoine1996,sansone2006} and more recently complemented by x-ray free-electron lasers (FELs)~\cite{duris2020,sun2026}, have opened new avenues for studying properties and behavior of matter~\cite{krausz2009,calegari2016advances,li2020HHG,fukuzawa2020}. In particular, they have enabled the development of ultrafast spectroscopic and imaging tools capable of probing microscopic motion on its natural timescale. Techniques such as attosecond streaking~\cite{hentschel2001,biswas2020}, reconstruction of attosecond beating by interference of two-photon transitions (RABBITT)~\cite{paul2001,muller2002}, high-harmonic spectroscopy~\cite{kraus2015}, time-resolved photoelectron spectroscopy~\cite{drescher2002}, ion momentum spectroscopy~\cite{dorner2000,frese2026}, attosecond transient absorption spectroscopy (ATAS)~\cite{goulielmakis2010}, and time-resolved x-ray diffraction~\cite{ulmer2026,yuan2025} have revolutionized the field of ultrafast science, providing unprecedented opportunities to investigate electronic and nuclear dynamics in atoms, molecules, and solids.

In ATAS, a sample is first driven out of equilibrium by a pump pulse, after which its evolving state is interrogated by a time-delayed probe pulse. By varying the delay between the pump and probe pulses and measuring the transmitted probe spectrum, one can track the evolution of the sample's optical response and gain insight into its underlying quantum dynamics. ATAS has been successfully employed to investigate a range of ultrafast phenomena, such as spin-orbit wave-packet motion in atoms~\cite{goulielmakis2010,kobayashi2017,kobayashi2018,chakraborty2026,volkov2026}, structural~\cite{kobayashi2019,kobayashi2019IBr,timmers2019,kobayashi2020,kobayashi2020a,rott2021,rebholz2021,matselyukh2025,matselyukh2025a} and electronic~\cite{timmers2019,kobayashi2020,matselyukh2022} dynamics in molecules, as well as coherent phonon motion~\cite{laurell2025} and dynamics of charge carriers in solids~\cite{schlaepfer2018}.

The theoretical framework underlying ATAS has been an active area of research in recent years, with studies focusing on elucidating how the underlying quantum dynamics is encoded in measured absorption spectra and on developing computational approaches to simulate these signals. A straightforward procedure to simulating ATAS is to numerically solve the time-dependent Schr\"odinger equation (TDSE), calculate the polarization response induced by the pump and probe fields, and obtain the absorption spectrum from the Fourier transform of the dipole moment (see, e.g., Ref.~\cite{tannor2007}). Given the generality of this non-perturbative formalism, it has been widely employed to simulate ATAS in atomic~\cite{gaarde2011,pfeiffer2012,pabst2012,chen2013,wu2016,li2016TA}, molecular~\cite{chen2020TA,skeidsvoll2020,ruberti2021}, and solid-state~\cite{cistaro2021} systems. In molecules, this approach has been extended to explicitly account for nuclear degrees of freedom, thereby capturing the interplay between electronic and nuclear dynamics in the transient absorption response~\cite{baekhoj2015,baekhoj2016,baekhoj2018,drescher2020}. However, the computational cost of numerically solving the molecular TDSE in the presence of the field makes this methodology extremely demanding.
%In atoms, it has been used to describe the broadening of the absorption lines caused by the perturbed free-induction decay~\cite{} and to investigate how temporal overlap between the pump and probe pulses induces laser dressing of atomic states~\cite{gaarde2011,pabst2012,wu2016}.

Rather than explicitly propagating the molecular TDSE in the presence of the probe field, the latter can be treated perturbatively, allowing the absorption response to be expressed in terms of time-dependent dipole-dipole correlation functions~\cite{mukamel1995book}. These correlation functions can, in principle, be computed explicitly, which has become a standard approach for incorporating vibrational coherences into the theoretical description of the absorption signals~\cite{heller1981,zimmermann2014,begusic2018,northey2020}. Although this approach can also be extended to account for electronic coherences~\cite{cavaletto2023}, it requires computing dipole-dipole correlation functions for every combination of initial and final states over long time intervals to achieve high energy resolution, which quickly renders such calculations computationally impractical.

Instead of solving the TDSE to obtain the dipole-dipole correlation functions, one can employ their spectral representation, which allows for a fully analytical formulation of the ATAS response in terms of the system's eigenstates and transition dipole moments~\cite{santra2011,baggesen2012}. This analytical form of ATAS provides a particularly transparent connection between the underlying dynamical processes and their spectral fingerprints, facilitating the interpretation of transient absorption spectra. Moreover, it provides a convenient starting point for further theoretical developments, such as extending ATAS to incorporate quantum light~\cite{yuan2026QTA}.

The spectral form of ATAS has been successfully used to simulate absorption spectra in atomic systems~\cite{goulielmakis2010,wirth2013,kolbasova2019,alarcon2026,chakraborty2026} and molecules with frozen nuclei~\cite{hollstein2017}, and has recently been extended to account for vibrational~\cite{golubev2021} and rotational~\cite{yuen2024} motion in the initially prepared wave packet in polyatomic molecules. Despite this progress, the existing spectral formulations of ATAS remain incomplete, as they do not explicitly account for the nuclear structure of the final electronic states accessed by the probe pulse. As we demonstrate below, these contributions are crucial for accurately describing the transient absorption response and capturing the interplay between electronic and nuclear dynamics.

In this Letter, we present a general theoretical framework and an efficient computational scheme for simulating ATAS in polyatomic molecules, explicitly incorporating the vibrational structure of all electronic states involved. We apply this framework to investigate electron-nuclear dynamics in the cyanogen chloride (ClCN) cation through transient absorption spectra associated with the carbon and nitrogen core-hole states of the molecule. We demonstrate the ability to resolve the electronic and nuclear dynamics in the system, track instantaneous charge localization within the molecule, identify the vibrational modes involved in the dynamics, and pinpoint those responsible for the decoherence and subsequent recoherence of electronic oscillations. We, therefore, establish the spectral formulation of ATAS as a powerful tool for capturing coupled electron-nuclear dynamics in polyatomic molecules, providing access to both the underlying electronic coherences and their interplay with molecular vibrations.

\begin{figure}[t]
\includegraphics[width=8.5cm]{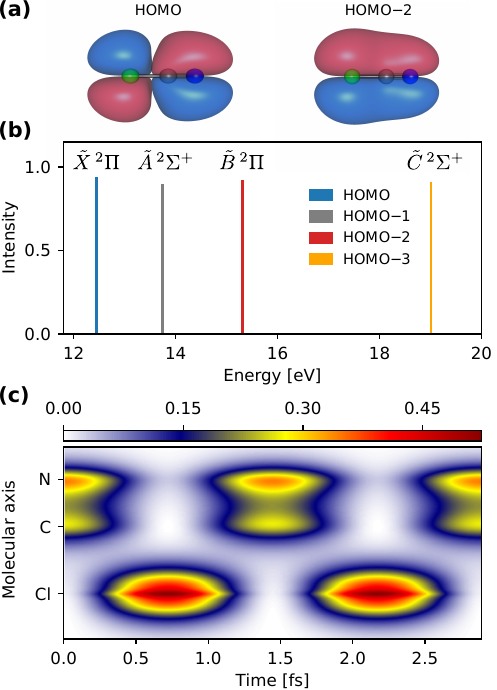}
\caption{Electronic structure and charge migration dynamics in ClCN cation. (a)~Doubly degenerate HOMO and \mbox{HOMO--2} $\pi$ orbitals of the molecule. (b)~Valence ionization spectrum computed using the EOM-CCSD-IP/aug-cc-pVDZ method. Each line is labeled by the corresponding cationic state and colored according to the molecular orbital from which the electron is predominantly removed. (c)~Time evolution of the hole density along the molecular axis following the preparation of a coherent superposition of the \Xst and \Bst cationic states. The relative phase of the two states is chosen such that the hole is initially localized on the carbon-nitrogen bond, from which it migrates toward the chlorine atom and back, with a period of approximately 1.45~fs.}
%\vspace*{-0.5cm}
\label{fig:spec_and_dynamics}
\end{figure}

Let us begin by considering the electronic structure and ionization spectrum of ClCN molecule. In its neutral ground state, the molecule has a linear equilibrium geometry, with the carbon atom forming a single bond with chlorine and a triple bond with nitrogen. The highest occupied molecular orbitals (HOMOs) of the system are doubly degenerate $\pi$ orbitals, arising from in-phase bonding combination of the carbon and nitrogen $2p$ atomic orbitals and out-of-phase antibonding combination of the carbon $2p$ and chlorine $3p$ atomic orbitals. A second pair of doubly degenerate $\pi$ orbitals, designated HOMO--2, is formed from the same atomic orbitals but involves in-phase combinations that are bonding across both the C$\equiv$N and C--Cl bonds. The energetically intermediate HOMO--1 is of $\sigma$ character and arises predominantly from lone-pair contributions localized on the chlorine and nitrogen atoms. The doubly degenerate HOMO and HOMO--2 orbitals, which will be central to the following discussion, are depicted in Fig.~\ref{fig:spec_and_dynamics}(a). Other relevant molecular orbitals and details of the utilized computational procedure are provided in Sec.~I of the Supplemental Material (SM) document.
%These and other uncorrelated reference orbitals for subsequent calculations were obtained at the Hartree--Fock level using the aug-cc-pVDZ basis set.

The valence ionization spectrum, calculated using the equation-of-motion coupled-cluster with single and double excitations for ionization potential (EOM-CCSD-IP) method and presented in Fig.~\ref{fig:spec_and_dynamics}(b), exhibits distinct peaks, each originating almost exclusively from the removal of an electron from a single molecular orbital. The lowest ionic states of ClCN are the doubly degenerate \Xst (HOMO)$^{-1}$, the singly degenerate \Ast (\mbox{HOMO--1})$^{-1}$, the doubly degenerate \Bst (\mbox{HOMO--2})$^{-1}$, and the singly degenerate \Cvst (HOMO--3)$^{-1}$. The absence of the hole-mixing~\cite{cederbaum1999,breidbach2003} and other correlation effects in the spectra indicates the validity of the molecular orbital picture of ionization, consistent with the previous theoretical studies of ClCN molecule~\cite{holland2000}.

\begin{figure*}[t]
    \centering
    \includegraphics[width=\textwidth]{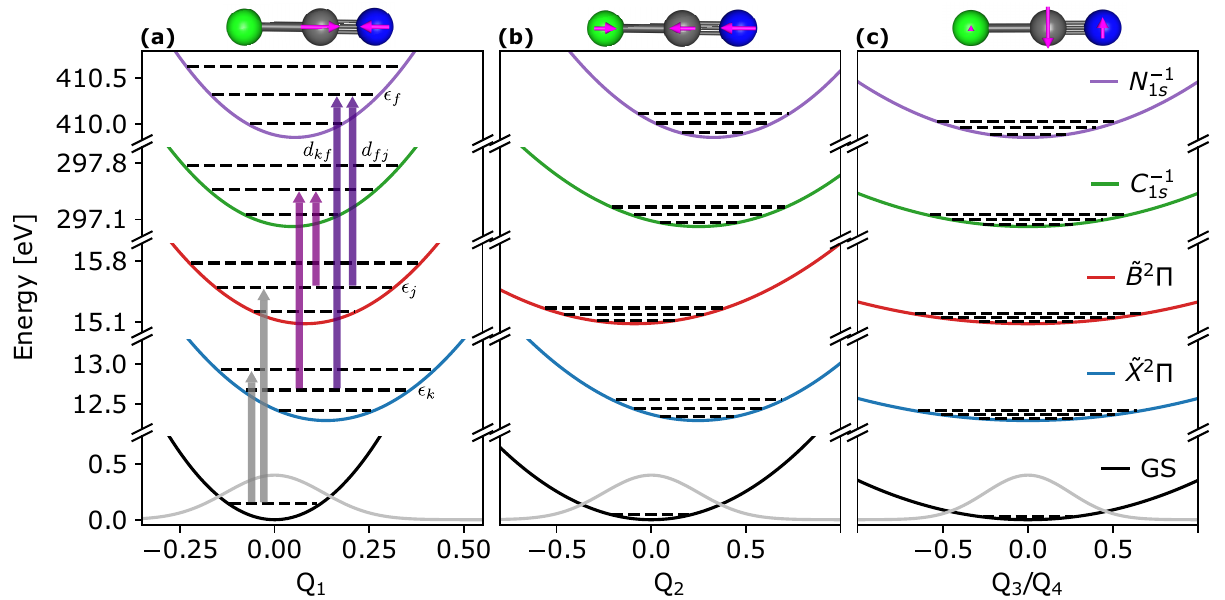}
\caption{Potential energy surfaces (PESs) of the electronic states included in the simulations, shown along the normal-mode coordinates of the neutral ground state: (a)~asymmetric stretching mode, (b)~symmetric stretching mode, and (c)~doubly degenerate bending modes. The corresponding nuclear displacement patterns are illustrated above each panel. From bottom to top, the PESs correspond to the neutral ground state (GS), the valence cationic states \Xst and \Bst, and the core-ionized states \Cst and \Nst. Dashed lines indicate the lowest vibrational levels of each state, and the gray curve depicts the ground vibrational state, $\ket{\chi_0^{\text{GS}}}$, of the neutral molecule. The arrows in panel (a) schematically show the simulated pump-probe process: ionization (gray arrows) prepares a coherent wave packet of vibronic \Xst and \Bst states, which is subsequently probed via transitions to a common vibronic level of the \Cst (magenta arrows) or \Nst (purple arrows) state. The resulting spectral signatures of the dynamics depend on the relative strengths of the contributing transition amplitudes and phases of the initial wave-packet components.}
%\vspace*{-0.5cm}
\label{fig:PESs}
\end{figure*}

The negligible correlation effects in the lowest ionic states of ClCN indicate that a sudden removal of an electron from any of its valence orbitals is unlikely to induce significant electronic motion. At the same time, the spatial characteristics of the HOMO and HOMO--2 orbitals, which are delocalized over the entire system, suggest that a coherent superposition of the first and the third ionic states, to which these orbitals contribute, may give rise to charge migration between distinct regions of the molecule. Experimentally, such a selective superposition of the desired ionic states can be achieved by exploiting the strong dependence of the ionization cross sections of individual ionic states on the photon energy of the ionizing laser pulse and on the relative orientation of the molecule with respect to its polarization. In Sec.~II of SM, we calculate the photoelectron spectra generated by a 3.65~fs Gaussian pulse, linearly polarized along the molecular axis and centered at 17.04~eV, corresponding to a hypothetical 11th harmonic of 800~nm field driving the HHG. We demonstrate that the dominant ionization channels for such ionizing laser correspond to \Xst and \Bst cationic states of the molecule, thus favoring the preparation of the desired coherent superposition.

%Experimentally, such a selective superposition of the desired ionic states can be achieved by controlling the molecular orientation with respect to the polarization of the ionizing laser pulse and exploiting the strong dependence of the ionization cross sections of individual ionic states on the molecular orientation. In Fig.~\ref{fig:spec_and_dynamics}(b), we show the total photoionization cross section for laser polarization perpendicular to the molecular axis (see Sec.~II of SM for details). It is, indeed, seen that the dominant ionization channels for such ionizing laser correspond to \Xst and \Bst cationic states of the molecule, thus favoring the preparation of the desired coherent superposition.
%calculated using the Dyson orbital approach as implemented in the ezDyson software package~\cite{}

The dynamics of the positive charge following the preparation of the coherent mixture of the first and third cationic states is shown in Fig.~\ref{fig:spec_and_dynamics}(c). As can be seen, the resulting electron motion is characterized by pronounced oscillations of the positive charge, which migrates along the molecular chain from the carbon-nitrogen bond toward the chlorine atom and back. The period of these purely electronic oscillations is approximately 1.45~fs, originating from a 2.86~eV separation between the contributing ionic states. The initial localization of the hole, which is determined by the relative phase of the ionic states in the prepared wave packet, can in principle be chosen arbitrarily. Here, we choose the initial phase such that the positive charge is localized predominantly on the carbon-nitrogen bond. 

To observe the launched electron dynamics and investigate how it is influenced by the coupling with the nuclear motion, we employ time- and energy-resolved ATAS. The absorption cross section of a quantum system prepared in a coherent superposition of multiple states can be evaluated using the following expression~\cite{santra2011,golubev2021}:
%
%\begin{widetext}
\begin{equation}
\label{eq:sigma}
\begin{split}
    \sigma (\omega, & \tau) =
    \frac{4 \pi \omega}{c}
    \text{Im} 
    \Bigg[
        \sum_{k,j} c_k^* e^{i \epsilon_k \tau} c_j e^{ -i \epsilon_j \tau } \\
        & \times \sum_{f} d_{kf} d_{fj}
        \left(
            \frac{1}{\tilde{\epsilon}_f - \epsilon_k - \omega} + 
            \frac{1}{\tilde{\epsilon}_f^* - \epsilon_j + \omega}
        \right)
    \Bigg],
\end{split}
\end{equation}
%\end{widetext}
%
where $\omega$ denotes the photon energy, $\tau$ is the measurement time, and $c$ is the speed of light in vacuum. The quantities $d_{kf}=\bra{\psi_k} \hat{d} \ket{\psi_f}$ and $d_{fj} = \bra{\psi_f} \hat{d} \ket{\psi_j}$ are transition dipole matrix elements connecting the initial states $\ket{\psi_k}$ and $\ket{\psi_j}$ with the final state $\ket{\psi_f}$, whose corresponding energies are $\epsilon_k$, $\epsilon_j$, and $\tilde{\epsilon}_f$. The energies of the final states are taken to be complex, $\tilde{\epsilon}_f = \epsilon_f - i(\Gamma/2)$, to account for their finite lifetimes, where $\Gamma$ denotes the corresponding linewidth. The coefficients $c_j$ are, in general, complex amplitudes that define the contribution of the states $\ket{\psi_k}$ and $\ket{\psi_j}$ to the initial wave packet.

In application to molecular problems, the states $\ket{\psi_j}$ represent molecular rovibronic states, i.e., coupled electronic, vibrational, and rotational eigenstates of the molecule. Neglecting rotational motion in the present application and assuming the validity of the Born--Oppenheimer approximation, the molecular states can be expressed as products of electronic and vibrational states, $\ket{\psi_j}=\ket{\Phi_J}\ket{\chi_{\nu}^{J}}$, where $J$ and $\nu$ are indices labeling the electronic state and the vibrational level within a given electronic state, respectively, and $j$ is a composite index labeling the corresponding vibronic state. To obtain these states, we first solve the time-independent electronic Schr\"odinger equation at fixed nuclear configurations, yielding the electronic eigenstates $\ket{\Phi_J}$ and their corresponding potential energy surfaces (PESs). Solving the nuclear Schr\"odinger equation on each PES, we obtain the vibrational states $\ket{\chi_{\nu}^{J}}$ and the corresponding energies $\epsilon_j=\epsilon_{\nu}^J$. To describe optical transitions between the molecular states, we employ the Condon approximation, in which the electronic transition dipole moments are assumed to be independent of nuclear coordinates. This yields $d_{fj} = d_{FJ} \braket{\chi_{\mu}^{F}}{\chi_{\nu}^{J}}$, where $d_{FJ}=\bra{\Phi_F}\hat{d}\ket{\Phi_J}$ is the electronic transition dipole moment and $\braket{\chi_{\mu}^{F}}{\chi_{\nu}^{J}}$ is the Franck--Condon overlap integral between the vibrational states. Details of the utilized computational procedure are provided in Secs.~III and~IV of SM.

As a linear triatomic molecule, ClCN has four vibrational modes: symmetric stretching, asymmetric stretching, and doubly degenerate bending, as illustrated at the top of each panel in Fig.~\ref{fig:PESs}. We use the normal-mode coordinates of the neutral ground electronic state as a common reference for visualizing the nuclear degrees of freedom of the system. Panels (a)-(c) of Fig.~\ref{fig:PESs} show the PESs and selected vibrational energy levels of the neutral ground state, the two initial cationic states, \Xst and \Bst, and the two final core-ionized states, \Cst and \Nst, along the normal modes. As can be seen, the PESs exhibit different curvatures and both vertical and horizontal displacements relative to one another, with these differences varying across the vibrational modes and electronic states. These distinct features of the PESs and the corresponding vibrational levels of the valence electronic states give rise to coupling between electronic and nuclear motions in the initial wave packet. Likewise, the PESs and vibrational levels of the final core-ionized states play an equally important role in determining the ATAS response, as we demonstrate next.

\begin{figure*}[t]
\centering
\includegraphics[width=\textwidth]{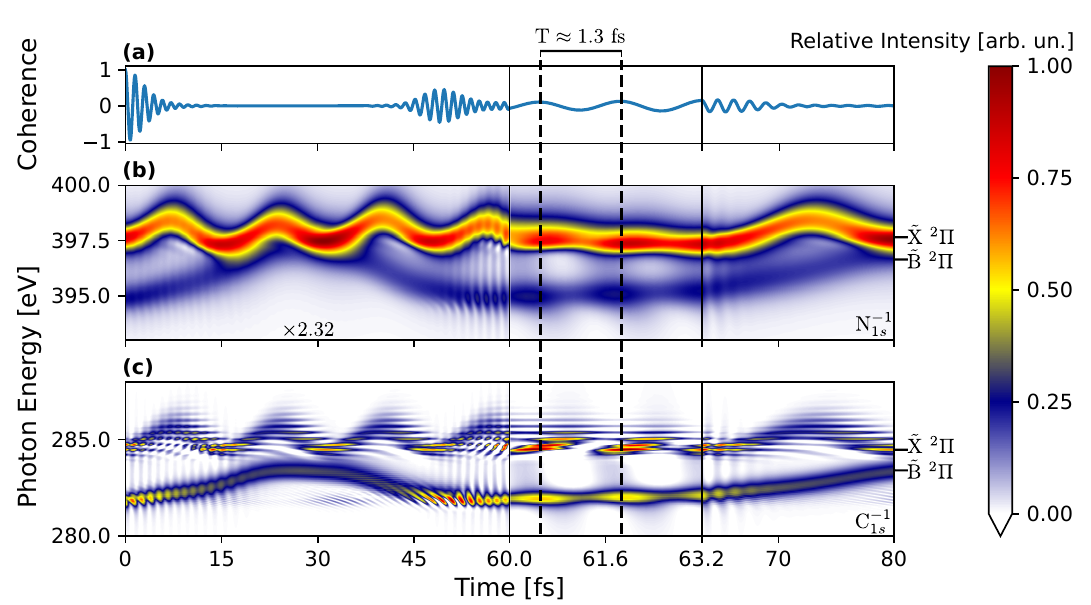}
\caption{Time- and energy-resolved attosecond transient absorption spectroscopy (ATAS) signals probing the electron-nuclear dynamics following ionization in the ClCN cation. (a)~Electronic coherence between the \Xst and \Bst cationic states. Owing to the nuclear motion, the coherence decays within the first 10~fs and partially revives at approximately 45~fs. (b), (c)~Transient absorption spectra in the energy regions corresponding to transitions from the initial valence states to the \Nst and \Cst core-ionized states, respectively. The absorption lines clearly reflect the fingerprints of the underlying dynamics: their central positions exhibit slow oscillations associated with vibrational motion, while rapid modulations of their intensities reveal the underlying electronic beatings. The inset shows the 60--63.2~fs interval on an expanded time scale, revealing in-phase oscillations in the \Nst and \Cst regions that reflect the alternating localization of the hole on the carbon-nitrogen bond and chlorine atom.}
%transitioning to a \Nst hole state [panel b] and a \Cst hole state [panel c]. The electronic coherence is plotted in panel a). The spectra for the \Nst transition is calculated with a lifetime of $\tau = 6.3$ fs, while the \Cst transition is calculated with a lifetime of $\tau = 41.3$ fs. The coherence decays after about 10 fs and recoheres at 45 fs. The spectra is seen to exhibit fast electronic oscillations roughly in step with the presence of coherence. During the time interval 60.0 fs - 63.2 fs, it is seen that the absorption lines oscillate out of phase. This is because the product of electronic dipole moments 
% $\Xst \rightarrow \Nst$,  $\Bst \rightarrow \Nst$ 
%$D_{\Xst \rightarrow \Nst}$  $D_{\Bst \rightarrow \Nst}$ 
%have a relative minus sign as compared to 
%$D_{\Xst \rightarrow \Cst}$  $D_{\Bst \rightarrow \Cst}$,
%all of which were computed ab initio. Panel b) is normalized to have the same maximum absorption value as panel c) by multiplying by a factor of 2.28.
%\vspace*{-0.5cm}
\label{fig:spectra}
\end{figure*}

Starting from the ground vibrational state, $\ket{\chi_0^{\text{GS}}}$, of the neutral molecule, we construct the initial electron-nuclear wave packet by projecting this state onto the manifold of valence vibronic states of the cation. The dynamics of the created wave packet enters Eq.~(\ref{eq:sigma}) through the coefficients $c_j = c_{\nu}^J = \braket{\chi_\nu^{J}}{\chi_0^{\text{GS}}}$, which, for each electronic state $J$, also determine the nuclear wave packet $\ket{\chi_J(t)}=\sum_{\nu} c_{\nu}^J e^{-i \epsilon_{\nu}^J t} \ket{\chi_\nu^{J}}$, propagating in this state. The overlap of time-dependent nuclear wave packets evolving in the \Xst and \Bst electronic states of ClCN is shown in Fig.~\ref{fig:spectra}(a). This quantity, known as the electronic coherence~\cite{arnold2017,vacher2017,despre2018,golubev2020TGA,scheidegger2022,scheidegger2025PNAS}, characterizes the effects of nuclear motion on the electronic dynamics. It is seen that the electronic motion in ClCN gradually decays over the first 10~fs of its evolution, followed by a partial revival at approximately 45~fs, albeit with a reduced magnitude. Furthermore, the electron-nuclear coupling leads to a shift in the electronic oscillation period from 1.45~fs to approximately 1.3~fs relative to the purely electronic dynamics shown in Fig.~\ref{fig:spec_and_dynamics}(c).

%The vibrational energies for each potential energy surface are shown in Figure 2. For the ground state, only the zero-point energy is shown as we took this as the initial state for the simulations. The ground state wave function is heuristically plotted in gray in panel a) over the ground electronic state of ClCN.
%To reconstruct this state in the cationic system, multiple excitations in both \Xst and \Bst were needed. 
%Since the normal modes and frequencies of each electronic state are different, the spacing in vibrational energy is different for each electronic state.
%Multiple vibrational excitations are populated for both \Xst and \Bst, and due to this they undergo vibrational dynamics. 
%In panel a), the arrows indicate the nature of the simulation: the ground state is projected into the two cationic states \Xst and \Bst, forming a coherent superposition, which is then probed to a \Cst and a \Nst state.

The transient absorption spectra, calculated using Eq.~(\ref{eq:sigma}), are presented in Figs.~\ref{fig:spectra}(b) and~\ref{fig:spectra}(c), covering the energy ranges associated with transitions to the \Nst and \Cst core-ionized states, respectively. The linewidths of the final states were set to $\Gamma=0.656$~eV for \Nst and $\Gamma=0.1$~eV for \Cst~\cite{man2021}. As can be seen, each spectrogram exhibits dynamics on multiple timescales (see also Sec.~V of SM), reflecting both the ultrafast electronic beatings arising from the interference between the coherently populated \Xst and \Bst states and the vibrational motion, manifested as shifts in the central positions of the absorption lines. In particular, two distinct vibrational periodicities are observed in both spectrograms: a faster oscillation with a period of 16.3~fs, associated with the asymmetric stretching mode, and a slower oscillation with a period of 57.4~fs, associated with the symmetric stretching mode. Interestingly, in both \Nst and \Cst energy regions, the absorption lines associated with transitions from the \Xst state predominantly exhibit oscillations at the faster asymmetric stretching frequency, as illustrated by the upper absorption lines in both spectrograms. In contrast, the absorption lines associated with the \Bst state primarily follow the slower symmetric stretching dynamics, although with visible signatures of the faster vibrational mode, as reflected in the lower absorption lines. These distinct behaviors of the absorption lines are a direct consequence of the relative shapes and horizontal displacements of the involved PESs.

As can be seen in Fig.~\ref{fig:PESs}, the PESs of both valence cationic states, \Xst and \Bst, are horizontally displaced relative to the neutral ground-state PES along the asymmetric and symmetric stretching coordinates, whereas they are nearly parallel to each other along the bending coordinates. It is therefore expected that the considered ionization process induces vibrational dynamics primarily on timescales associated with the stretching modes, while the bending modes remain largely inactive due to the negligible displacement of the corresponding PESs and, consequently, their minimal excitation beyond the ground vibrational state. However, the fact that particular dynamical processes can be induced in the system does not necessarily mean that they will be observable in the spectra.

It is seen from Fig.~\ref{fig:PESs}(b) that the horizontal displacement of the \Xst state PES relative to the neutral ground-state PES is considerably more pronounced than that of the \Bst state, for which the displacement is much smaller, though still present. This indicates that the slow vibrational mode must have a larger amplitude in the \Xst state than in the \Bst state. However, as seen in Figs.~\ref{fig:spectra}(b) and~\ref{fig:spectra}(c), the absorption lines associated with transitions from the \Xst state show no clear signatures of this slow vibrational motion, whereas the corresponding signatures are clearly visible in the absorption lines originating from the \Bst state. This apparent discrepancy can be explained by considering the relative horizontal displacements of the initial- and final-state PESs involved in the probe step. It is seen from Fig.~\ref{fig:PESs}(b) that PESs of \Xst, \Cst, and \Nst states are nearly parallel to each other along the considered vibrational coordinate. Consequently, the photon energies required to promote the time-dependent nuclear wave packet from the \Xst state to the respective core-ionized states are largely insensitive to the position of the wave packet along this coordinate. Thus, despite the large-amplitude motion of the symmetric stretching mode in the \Xst state, its dynamics leaves no clear signature in the considered ATAS signal. The same logic applies to the fast asymmetric stretching mode. Figure~\ref{fig:PESs}(a) indicates that the PESs of both \Xst and \Bst states exhibit substantial displacements along this vibrational coordinate with respect to the PES of the ground neutral state, suggesting pronounced fast vibrational dynamics in both ionic states. However, owing to the relative displacement of the initial and final PESs involved in ATAS, this motion is expected to have a more pronounced effect on the absorption spectrum associated with the \Xst state than for the \Bst state, as is indeed observed in the calculated spectra in Figs.~\ref{fig:spectra}(b) and~\ref{fig:spectra}(c).

%It is not surprising that these oscillations are independent of the probe state as they correspond to the populated electronic states vibrating. 
%The \Xst state has 38\% of its population distributed amongst excitations of the C-N stretch mode, as opposed to 35\% population in excitations of the Cl-C stretch mode (26\% of its population lies in the zero-point energy ground vibrational state). 
%The C-N stretch mode appears most strongly in its spectra, causing 16.3 fs oscillations in the line position, though it also oscillates with the periodicity of the Cl-C stretch mode, albeit less visibly. Conversely, the \Bst state has 87\% of its population distributed within excitations of the Cl-C stretch mode, as opposed to only 2\% of its population being spread amongst the C-N stretch mode, so its vibrational dynamics manifest on the slower time scale according to the mode it predominantly populates. 

The correspondence between the PESs of the initial and final electronic states plays an even more important role in determining whether electronic beatings can be resolved in the ATAS signal. In general, observing the coherence between two quantum states in ATAS requires probing both states through transitions to a common final state, with significant transition dipole moments for both transitions. While the relative arrangement of the PESs along the asymmetric stretching coordinate [see Fig.~\ref{fig:PESs}(a)] is quite favorable for connecting vibronic levels of the \Xst and \Bst states to a common vibronic level of either the \Cst or \Nst states, the situation is considerably different for the PESs along the symmetric stretching coordinate [see Fig.~\ref{fig:PESs}(b)]. In the latter case, the large horizontal displacement between the \Bst and \Nst PESs, together with their different curvatures (see Table~III of the SM), leads to both the magnitudes and phases of the Franck--Condon factors for transitions between vibronic levels of the \Bst and \Nst states being poorly aligned with those for transitions from \Xst to \Nst. As a result, the interference between transitions originating from the \Xst and \Bst states and terminating in a common vibronic level of the \Nst state is strongly suppressed. This significantly reduces the contribution of the electronic coherence between the \Xst and \Bst states to the ATAS signal, making the corresponding electronic beatings difficult to resolve. Indeed, the calculated spectra [see Figs.~\ref{fig:spectra}(b) and~\ref{fig:spectra}(c)] show that the signatures of electronic coherence are considerably less pronounced in the \Nst energy region than in the \Cst region.

Interestingly, the electronic beatings in the \Nst energy region become more visible during the recoherence occurring at approximately 50~fs than at the initial time, despite the overall reduction in electronic coherence [see Figs.~\ref{fig:spectra}(a) and~\ref{fig:spectra}(b)]. The mechanism responsible for the changes in the contrast of electronic beatings is the relative phase between transitions involving different initial vibronic states. The periodicity of the interference fringes in the spectra is determined by the energy difference between the involved states. Since the PESs of the \Xst and \Bst states have different curvatures and are each populated over multiple vibrational levels, the energy separations between contributing transitions, and consequently their electronic beating periods, vary across the vibrationally resolved absorption lines. When individual absorption lines overlap and their oscillations are synchronized in phase, they give rise to a combined spectral feature with enhanced intensity due to constructive interference, as is indeed observed in the \Nst energy region at around 50~fs (see Sec.~VI of SM for discussion). This effect is even more pronounced for the less strongly overlapping vibronic absorption lines in the \Cst region, also around 50~fs, where the initially tilted fringes become more aligned as the oscillations at different spectral positions synchronize.

When the phases of the vibronic absorption lines are well synchronized, causing them to behave similarly to purely electronic absorption lines, the ATAS signal can be used to track the instantaneous charge localization in the system. The inset of Fig.~\ref{fig:spectra} provides an enlarged view of the time interval between 60 and 63.2~fs, revealing that the absorption lines in the \Nst region oscillate in-phase with those in the \Cst region. This indicates that the charge density undergoes alternating localization at the carbon-nitrogen bond and chlorine atomic site, with an increase in the absorption signal when the charge density is localized at the carbon-nitrogen bond and a decrease in signal when the charge is localized around the chlorine atom. The period of the spectral oscillations is approximately 1.3~fs, in excellent agreement with the corresponding beating period of the electronic coherences. This establishes a direct connection between the measured ATAS signal, an experimentally accessible observable, and the underlying electronic coherences, which manifest themselves as sub-femtosecond charge redistribution between atomic sites within the molecule.

The simultaneous observation of electronic and nuclear oscillations in ATAS signals provides a unique opportunity to unravel the mechanisms governing correlated electron-nuclear dynamics. In particular, both the \Xst and \Bst absorption lines exhibit signatures of nuclear motion along the asymmetric stretching coordinate in both energy regions, although these signatures are less pronounced for the \Bst state. In contrast, large-amplitude oscillations associated with the symmetric stretching mode are observed almost exclusively in the \Bst absorption lines. This observation indicates substantially different equilibrium displacements of the \Xst and \Bst PESs relative to the common final-state PES along the symmetric stretching coordinate, and, consequently, a significant relative displacement between the \Xst and \Bst PESs along this mode. This displacement, in turn, is the primary source of decoherence in the electronic oscillations, as it leads to the separation of the initially perfectly overlapping nuclear wave packets evolving on the respective PESs. Another interesting feature is the reappearance of electronic beatings in the spectra around 45~fs, coinciding with the return of the absorption lines to their initial energies, which indicates that recoherence occurs in the vicinity of the Franck--Condon region of the molecule. All these observations, drawn directly from the spectra, highlight the remarkable capability of ATAS to resolve the underlying microscopic electron-nuclear dynamics in molecules.

In conclusion, we have established a general spectral formulation of ATAS for polyatomic molecules that treats electronic and vibrational degrees of freedom on equal footing across all electronic states involved. Applying this framework to charge migration in the ClCN cation, we have shown that the vibrational structure of the final core-ionized states fundamentally shapes the transient absorption response (see Sec.~VII of the SM for a comparison with ATAS calculations in which nuclear motion is accounted for only in the initial states). We found that the relative arrangement of the initial- and final-state PESs determines which vibrational modes leave observable signatures in the spectra, such that even large-amplitude nuclear motion can remain spectroscopically invisible when the corresponding PESs are nearly parallel. Furthermore, the relative arrangement and curvature of the PESs govern whether and how electronic coherences manifest in the ATAS signal, as their observation requires sufficiently large Franck--Condon factors connecting different initial states to a common final state, as well as favorable interference between the corresponding vibronic transitions. Consequently, the ability of ATAS to resolve electronic beatings and nuclear dynamics in the initial states depends strongly on the choice of the final state. The present framework thus provides a tool for identifying optimal final-state manifolds for probing specific electronic and nuclear dynamics, while enabling quantitatively accurate and efficient simulations of the corresponding ATAS spectra.

\begin{acknowledgments}
The computational part of this research is based upon High Performance Computing (HPC) resources supported by the University of Arizona TRIF, UITS, and Research, Innovation, and Impact (RII) and maintained by the UArizona Research Technologies department. The authors acknowledge the financial support from the U.S. Department of Energy (DOE), Office of Science, Basic Energy Sciences (BES) under Award \#DE-SC0024182.
\end{acknowledgments}

\bibliography{ATAS_vib_references.bib}

\end{document}

\title{Supplementary Material for ``Vibrationally Resolved Attosecond\\ Transient Absorption Spectroscopy of Polyatomic Molecules''}%

\author{Karl Hauser}
\affiliation{Department of Physics, University of Arizona, Tucson, Arizona 85721, USA}

\author{Nikolay V. Golubev$^\dagger$}
\email{ngolubev@arizona.edu}
\affiliation{Department of Physics, University of Arizona, Tucson, Arizona 85721, USA}

\date{\today}

\begin{abstract}
In this Letter, we present an extension of the attosecond transient absorption spectroscopy (ATAS) to polyatomic molecules that explicitly accounts for the vibrational structure of all electronic states involved. We apply our technique to investigate charge migration and its coupling to the nuclear motion in the cyanogen chloride (ClCN) cation. Here, we present additional details of the performed simulations. In Sec.~\ref{sec:el_struct}, we describe the electronic structure of ClCN and the computational methods used to characterize its neutral ground state and valence- and core-ionized states. Section~\ref{sec:ioniz} contains the details of the calculations of photoionization cross-sections used to identify the conditions for preparing a desired superposition of initial states. In Secs.~\ref{sec:NM_and_PESs} and~\ref{sec:comp_scheme}, we present the computational procedures for obtaining the potential energy surfaces (PESs), normal modes, and vibrational states, as well as for evaluating the Franck--Condon factors between the vibrational levels of different electronic states. In Sec.~\ref{sec:spectra}, we present the Fourier analysis of the computed spectra with respect to the time delay. In Sec.~\ref{sec:lifetime}, we investigate the influence of the core-hole lifetime on the spectra. Finally, in Sec.~\ref{sec:ATAS_initial_only}, we compare the vibrationally resolved ATAS signals with those obtained by accounting for nuclear motion only in the initial states.
\end{abstract}

\pacs{Valid PACS appear here}
\maketitle

\newpage

\section{Electronic structure of cyanogen chloride molecule}
\label{sec:el_struct}

Our calculations started with finding an equilibrium geometry of ClCN molecule. This and all subsequent electronic structure simulations were carried out with the augmented correlation-consistent polarized valence double-zeta (aug-cc-pVDZ)~\cite{kendall1992} basis set using Q-Chem software package~\cite{epifanovsky2021}. The geometry of the neutral molecule in its ground electronic state was optimized using the coupled cluster singles and doubles (CCSD) approach~\cite{bartlett2007}. In agreement with its known structure~\cite{holland2000}, the molecule is found to be linear, with the carbon atom forming a single bond with chlorine and a triple bond with nitrogen. The optimized Cl--C and C$\equiv$N bond lengths are 1.66 and 1.17~\AA, respectively.

\begin{figure}[t]
    \centering
    \includegraphics[]{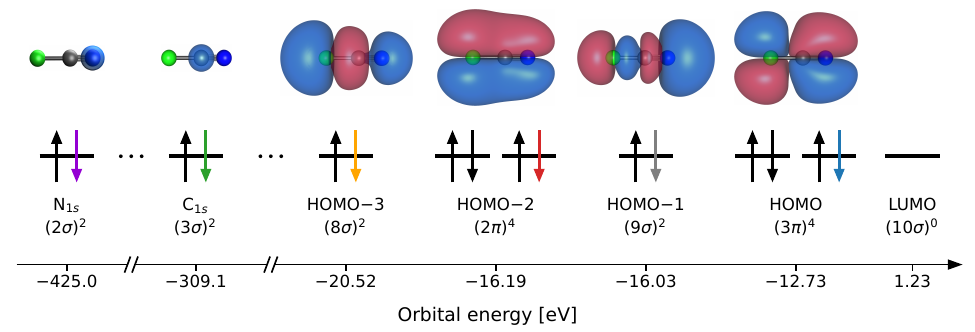}
    \caption{Hartree--Fock molecular orbitals of ClCN relevant for the present study, computed with the aug-cc-pVDZ basis set.}
    \label{fig:orbitals}
\end{figure}

The noncorrelated Hartree--Fock (HF) reference orbitals for the subsequent calculations were obtained using spherical-harmonic (pure) $d$ functions, resulting in 73 contracted basis functions in total. Although the molecule belongs to the $C_{\infty v}$ point group, the calculations were carried out in its largest Abelian subgroup, $C_{2v}$. The 30 electrons of the molecule occupy 15 molecular orbitals, giving the ground-state electronic configuration $(1\sigma)^2\allowbreak(2\sigma)^2\allowbreak(3\sigma)^2\allowbreak(4\sigma)^2\allowbreak(5\sigma)^2\allowbreak(1\pi)^4\allowbreak(6\sigma)^2\allowbreak(7\sigma)^2\allowbreak(8\sigma)^2\allowbreak(2\pi)^4\allowbreak(9\sigma)^2\allowbreak(3\pi)^4$. Among them, the $2\sigma$ ($\varepsilon = -425.0$~eV) and $3\sigma$ ($\varepsilon = -309.1$~eV) orbitals correspond to the N$_{1s}$ and C$_{1s}$ core orbitals, respectively. The valence orbitals relevant for the present study are the doubly degenerate HOMO ($3\pi$, $\varepsilon = -12.73$~eV), the HOMO--1 ($9\sigma$, $\varepsilon = -16.03$~eV), the doubly degenerate HOMO--2 ($2\pi$, $\varepsilon = -16.19$~eV), and the HOMO--3 ($8\sigma$, $\varepsilon = -20.52$~eV). The schematic energy-level diagram and spatial distributions of these orbitals are shown in Fig.~\ref{fig:orbitals}.

\suppressfloats[t]% keep Fig. 1 off the top of this page, so that it opens the next one

\begin{table}[t]
\caption{Vertical ionization energies (IE) of ClCN computed with the EOM-CCSD-IP (valence) and CVS-EOM-CCSD-IP (core) methods using the aug-cc-pVDZ basis set. For each cationic state, the irreducible representation (Irrep) in the $C_{2v}$ point group, the dominant electronic configuration, the amplitude of this configuration, and the pole strength, given by the weight of all one-hole configurations, are listed.}
\label{tab:IPs}
\begin{ruledtabular}
\begin{tabular}{llcccc}
State & Irrep & IE [eV] & Dominant configuration & Amplitude & Pole strength \\
\hline
$\tilde{X}\,^2\Pi$      & $B_1$, $B_2$ & 12.45  & $(3\pi)^{-1}$    & 0.966 & 0.942 \\
$\tilde{A}\,^2\Sigma^+$ & $A_1$        & 13.75  & $(9\sigma)^{-1}$ & 0.945 & 0.899 \\
$\tilde{B}\,^2\Pi$      & $B_1$, $B_2$ & 15.31  & $(2\pi)^{-1}$    & 0.958 & 0.925 \\
$\tilde{C}\,^2\Sigma^+$ & $A_1$        & 19.00  & $(8\sigma)^{-1}$ & 0.950 & 0.912 \\
%\hline
C$_{1s}^{-1}$           & $A_1$        & 297.27 & $(3\sigma)^{-1}$ & 0.901 & 0.812 \\
N$_{1s}^{-1}$           & $A_1$        & 410.28 & $(2\sigma)^{-1}$ & 0.896 & 0.803 \\
\end{tabular}
\end{ruledtabular}
\end{table}

The valence ionic states of ClCN$^+$ were computed using the equation-of-motion coupled-cluster method with single and double excitations for ionization potential (EOM-CCSD-IP)~\cite{stanton1994,krylov2008}. In this approach, the target $(N-1)$-electron states are generated by applying a linear excitation operator, which comprises one-hole ($1h$) and two-hole--one-particle ($2h1p$) operators, to the CCSD ground state of the neutral molecule. The resulting vertical ionization energies, together with the dominant $1h$ configurations, are summarized in Table~\ref{tab:IPs}. The four lowest cationic states, \mbox{$\tilde{X}\,^2\Pi$}, \mbox{$\tilde{A}\,^2\Sigma^+$}, \mbox{$\tilde{B}\,^2\Pi$}, and \mbox{$\tilde{C}\,^2\Sigma^+$}, are all dominated by a single $1h$ configuration, corresponding to the removal of an electron from the HOMO, HOMO--1, HOMO--2, and HOMO--3, respectively, with the leading amplitude exceeding 0.94 in absolute value. The next cationic states, found at 23.47 and 23.61~eV, are dominated by $2h1p$ (shake-up) configurations and possess negligible $1h$ amplitudes. They are, therefore, not accessible via direct one-photon ionization and are not considered in this work.

To compute the core-ionized states, which lie several hundred eV above the valence-ionized states and are embedded in a dense manifold of valence-excited and valence-ionized configurations, we employed the core-valence separation (CVS) approximation~\cite{cederbaum1980} within the EOM-CCSD-IP framework (CVS-EOM-CCSD-IP)~\cite{coriani2015,vidal2019}. The resulting \mbox{N$_{1s}^{-1}$} and \mbox{C$_{1s}^{-1}$} core-ionized states, corresponding to the removal of an electron from the $2\sigma$ and $3\sigma$ orbitals, respectively, are found at vertical ionization energies of 410.28~eV and 297.27~eV relative to the ground state of the neutral molecule (see Table~\ref{tab:IPs}).

The electronic transition dipole moments connecting the valence-ionized states \mbox{$\tilde{X}\,^2\Pi$} and \mbox{$\tilde{B}\,^2\Pi$} with the core-ionized states \mbox{C$_{1s}^{-1}$} and \mbox{N$_{1s}^{-1}$} were computed at the same level of theory and are listed in Table~\ref{tab:dipoles}. By symmetry, these transitions are polarized perpendicular to the molecular axis. As can be seen, for the \mbox{C$_{1s}^{-1}$} final state, the transition dipole moments from the \mbox{$\tilde{X}\,^2\Pi$} and \mbox{$\tilde{B}\,^2\Pi$} states are nearly equal in magnitude, whereas for the \mbox{N$_{1s}^{-1}$} final state, the transition dipole moment from \mbox{$\tilde{X}\,^2\Pi$} is almost twice as large as that from \mbox{$\tilde{B}\,^2\Pi$}.

\begin{table}[t]
\caption{Transition dipole moments (in atomic units) between the valence, \mbox{$\tilde{X}\,^2\Pi$} and \mbox{$\tilde{B}\,^2\Pi$}, and core, \mbox{C$_{1s}^{-1}$} and \mbox{N$_{1s}^{-1}$}, ionized states of ClCN$^+$, computed with the EOM-CCSD-IP and CVS-EOM-CCSD-IP methods using the aug-cc-pVDZ basis set. By symmetry, the components along the molecular axis vanish for these transitions, and only the components perpendicular to it are nonzero.}
\label{tab:dipoles}
\begin{ruledtabular}
\begin{tabular}{lcc}
 & C$_{1s}^{-1}$ & N$_{1s}^{-1}$ \\
\hline
$\tilde{X}\,^2\Pi$ & $0.0392$ & $0.0476$ \\
$\tilde{B}\,^2\Pi$ & $0.0469$ & $0.0274$ \\
\end{tabular}
\end{ruledtabular}
\end{table}

\section{Preparation of the initial wave packet}
\label{sec:ioniz}

To identify the conditions favoring population of the desired cationic states of ClCN, we first computed the photoionization cross sections of the individual ionization channels using the Dyson orbital formalism, as implemented in the ezDyson package~\cite{gozem2022}. Within this approach, the amplitude of the transition from the $N$-electron initial ground state $\Psi_0^{N}$ to the final state composed of the $(N-1)$-electron cationic state $\Psi_I^{N-1}$ and a photoelectron with momentum $\vec{k}$ is expressed through the Dyson orbital,
\begin{equation}
    \phi^{d}_{I}(\vec{r}_1) = 
        \sqrt{N} \int 
            \Psi_I^{N-1}(\vec{r}_2,\dots,\vec{r}_N)^{*}\, 
            \Psi_0^{N}(\vec{r}_1,\dots,\vec{r}_N)\, 
            d\vec{r}_2 \dots d\vec{r}_N,
\end{equation}
which plays the role of the effective orbital from which the electron is removed. Assuming that the photoelectron does not interact with the remaining bound electrons beyond the long-range Coulomb attraction of the cationic core, the differential cross section for a fixed molecular orientation reads (in atomic units)
\begin{equation}
    \frac{d\sigma_{I}}{d\Omega_{\vec{k}}} = 
        \frac{4\pi^2 E k}{c}\, g\, 
        \Big| 
            \bra{\phi^{d}_{I}} \vec{u}\cdot\vec{r} \ket{\Psi^{\text{el}}_{\vec{k}}} 
        \Big|^2,
\label{eq:cs}
\end{equation}
where $E$ is the photon energy, $k=\sqrt{2(E-\text{IE}_I)}$ is the photoelectron momentum determined by the applied photon energy and the ionization energy $\text{IE}_I$ of the channel, $\vec{u}$ is the polarization vector of the ionizing field, $\ket{\Psi^{\text{el}}_{\vec{k}}}$ is the photoelectron wave function, and $g$ accounts for the spin degeneracy of the ionized orbital. The total ionization cross section of each channel, $\sigma_{I}(E)$, is obtained by integrating over all photoelectron emission directions~$\Omega_{\vec{k}}$.

We calculated the Dyson orbitals connecting the CCSD ground state of the neutral ClCN to its valence cationic states computed at EOM-CCSD-IP/aug-cc-pVDZ level of theory (see Sec.~\ref{sec:el_struct}). To calculate the photoelectron continuum, the photoelectron wave function was represented by a linear combination of Coulomb partial waves with charge $+1$, centered at the respective Dyson-orbital centroids. We included angular momenta up to $l=5$ and sampled the photoelectron momenta from $k=0.1$ to $8.1$~a.u. with 81 points for each calculation. We used a Cartesian grid of $201^3$ points spanning $[-10, 10]$~bohr in each direction for integration.

\begin{figure*}[htbp]
    \centering
    \includegraphics[width=\textwidth]{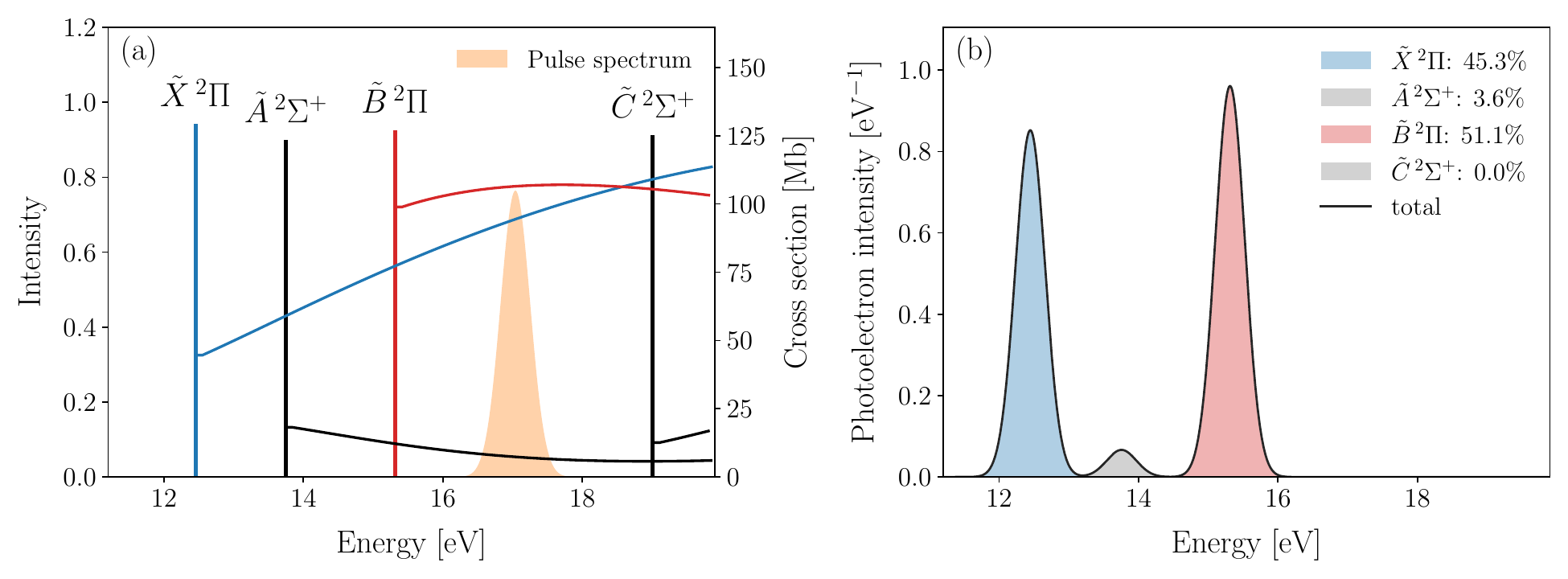}
    \caption{Ionization of ClCN by a short Gaussian pulse linearly polarized along the molecular axis. (a)~Valence ionization spectrum calculated using the EOM-CCSD-IP/aug-cc-pVDZ method (vertical sticks, height given by the pole strength of each cationic state) and the state-resolved photoionization cross sections as functions of the photon energy (solid lines). (b)~Photoelectron spectrum as a function of the binding energy, produced by the action of a laser pulse centered at a photon energy of 17.04~eV and with a spectral bandwidth of 0.5~eV [shown by the orange shaded area in~(a)]. The filled areas show the contributions of the individual cationic states, and the populations of these states are listed in the legend.}
    \label{fig:ioniz}
\end{figure*}

The state-resolved ionization cross sections calculated using Eq.~(\ref{eq:cs}) for the polarization of the ionizing field parallel to the molecular axis are shown in Fig.~\ref{fig:ioniz}(a). As can be seen, the ionization channels leading to the $\tilde{X}\,^2\Pi$ and $\tilde{B}\,^2\Pi$ states, which correspond to the removal of an electron from the $\pi$ orbitals, have the largest cross sections in the considered energy range. The cross section of the $\tilde{X}\,^2\Pi$ channel increases monotonically with the photon energy above the threshold, whereas that of the $\tilde{B}\,^2\Pi$ channel is already large at the threshold and remains nearly constant, exhibiting only a broad shallow maximum. In contrast, the cross sections of the $\tilde{A}\,^2\Sigma^+$ and $\tilde{C}\,^2\Sigma^+$ channels, associated with the ionization from the $\sigma$ orbitals, are considerably smaller. The cross section of the $\tilde{A}\,^2\Sigma^+$ channel is largest at the threshold and gradually decreases with increasing photon energy, while that of the $\tilde{C}\,^2\Sigma^+$ channel remains small in the vicinity of its threshold. Consequently, at photon energies between the ionization thresholds of the $\tilde{B}\,^2\Pi$ and $\tilde{C}\,^2\Sigma^+$ states, the ionization into the $\tilde{X}\,^2\Pi$ and $\tilde{B}\,^2\Pi$ states is much more probable than into the $\tilde{A}\,^2\Sigma^+$ state, and the cross sections of the former two channels become comparable.

Using the obtained ionization cross sections, we simulated the photoelectron spectra produced by a short ionizing pulse acting on the neutral ClCN molecule. Within the one-photon sudden ionization approximation, the probability of detecting a photoelectron with kinetic energy $E_k$, corresponding to the formation of the cationic state $\Psi_I^{N-1}$, is given by
\begin{equation}
    \frac{d P_I}{d E_k} = \sigma_I(E_k + \text{IE}_I)\, S(E_k + \text{IE}_I),
    \label{eq:pes}
\end{equation}
where $S(E)$ denotes the spectral intensity of the pulse. Assuming a Gaussian pulse linearly polarized along the molecular axis, centered at a photon energy of 17.04~eV (the 11th harmonic of a hypothetical 800~nm driving field used to generate such a pulse via HHG) and with a spectral bandwidth of 0.5~eV (corresponding to a pulse duration of 3.65~fs), we computed the state- and energy-resolved photoelectron spectra which are shown in Fig.~\ref{fig:ioniz}(b). As can be seen, the photoelectron spectrum is dominated by contributions from ionization into the $\tilde{X}\,^2\Pi$ and $\tilde{B}\,^2\Pi$ cationic states. The contribution of the $\tilde{A}\,^2\Sigma^+$ state is considerably smaller, owing to its relatively small ionization cross section for the considered polarization. The contribution of the $\tilde{C}\,^2\Sigma^+$ state is negligible because its ionization threshold lies above the spectral range of the pulse.

Integration of the state-resolved photoelectron spectra over the photoelectron kinetic energy yields the populations of the corresponding cationic states. The resulting populations of the $\tilde{X}\,^2\Pi$ and $\tilde{B}\,^2\Pi$ states are 45.3\% and 51.1\%, respectively, indicating that the two states are populated with nearly equal probabilities. In contrast, the $\tilde{A}\,^2\Sigma^+$ state acquires only 3.6\% of the total population, while the population of the $\tilde{C}\,^2\Sigma^+$ state remains below 0.1\%. Thus, ionization of ClCN by the considered laser pulse predominantly prepares the cation in a coherent superposition of the $\tilde{X}\,^2\Pi$ and $\tilde{B}\,^2\Pi$ states with nearly equal populations.

\section{Normal mode analysis and calculations of the potential energy surfaces}
\label{sec:NM_and_PESs}

To describe the nuclear motion in all electronic states involved in the simulations, namely the neutral ground state (GS), the valence-ionized states $\tilde{X}\,^2\Pi$ and $\tilde{B}\,^2\Pi$, and the core-ionized states \mbox{C$_{1s}^{-1}$} and \mbox{N$_{1s}^{-1}$}, we performed a normal mode analysis for each of these states. For the neutral GS, which has been computed at the CCSD level of theory as detailed in Sec.~\ref{sec:el_struct}, Q-Chem package provides analytical energy Hessians, from which the corresponding vibrational normal modes can be obtained directly. In contrast, for the valence- and core-ionized states described using the EOM-CCSD-IP and CVS-EOM-CCSD-IP methods, respectively, analytical Hessians are not available in Q-Chem. The numerically evaluated Cartesian Hessians, however, do not provide sufficient accuracy for a reliable determination of the vibrational normal modes. We therefore employ a more elaborate procedure, described in detail below, to obtain the corresponding vibrational modes.

As a linear triatomic molecule, ClCN has four vibrational degrees of freedom, corresponding to an asymmetric stretching mode, a symmetric stretching mode, and a doubly degenerate bending mode. For generality, however, we formulate the procedure for a nonlinear molecule comprising $N$ atoms, with $3N-6$ vibrational, three translational, and three rotational degrees of freedom.

To deal with the translational and rotational motions and to separate them from the internal degrees of freedom of the molecule, we first introduce the corresponding translational and rotational displacement vectors. The three translational vectors are given by
\begin{align}
\label{eq:transl}
    \vec{\mathcal{T}}_1 &= \left(\sqrt{m_1}\,\{1,0,0\},\dots,\sqrt{m_N}\,\{1,0,0\}\right), \nonumber\\
    \vec{\mathcal{T}}_2 &= \left(\sqrt{m_1}\,\{0,1,0\},\dots,\sqrt{m_N}\,\{0,1,0\}\right), \\
    \vec{\mathcal{T}}_3 &= \left(\sqrt{m_1}\,\{0,0,1\},\dots,\sqrt{m_N}\,\{0,0,1\}\right), \nonumber
\end{align}
where each curly bracket contains the three Cartesian components of the displacement of one atom. Each translation thus moves all atoms by the same amount in the same direction, preserving the molecular geometry. The translational vectors do not depend on the geometry and are therefore the same for all electronic states.

In contrast, the rotational vectors depend on the molecular geometry and must be constructed separately for each electronic state. For the state $I$, we first compute the moment of inertia tensor $\boldsymbol{\mathcal{I}}$ at the equilibrium geometry $\vec{R}_{I}$, with the atomic positions $\vec{R}_i=(R_{i,x},R_{i,y},R_{i,z})$ taken relative to the center of mass. The diagonal and off-diagonal elements of the inertia tensor are given by
\begin{equation}
    \mathcal{I}_{aa} = \sum_{i=1}^N m_{i}\left(R_{i,b}^2 + R_{i,c}^2\right), \qquad
    \mathcal{I}_{ab} = -\sum_{i=1}^N m_{i}\,R_{i,a}\,R_{i,b}, \quad a\neq b,
\end{equation}
where $\{a,b,c\}$ is any permutation of the Cartesian indices $\{x,y,z\}$. The diagonalization $\mathbf{X}^{T}\boldsymbol{\mathcal{I}}\,\mathbf{X} = \boldsymbol{\mathcal{I}}_{\text{p}}$ yields the principal moments of inertia $\boldsymbol{\mathcal{I}}_{\text{p}}$ and the principal axes $\mathbf{X} = ( \vec{X}_1,\vec{X}_2,\vec{X}_3 )$, which are used to generate the three rotational vectors
\begin{align}
\label{eq:rot}
    \vec{\mathcal{R}}^{I}_1 &= \Big(
    \sqrt{m_1}\,\{(\vec{R}_1 \cdot \vec{X}_2 ) \vec{X}_{3} - (\vec{R}_1 \cdot \vec{X}_3 ) \vec{X}_{2}\},
    \dots,
    \sqrt{m_N}\,\{(\vec{R}_N \cdot \vec{X}_2 ) \vec{X}_{3} - (\vec{R}_N \cdot \vec{X}_3 ) \vec{X}_{2}\}
    \Big), \nonumber\\
    \vec{\mathcal{R}}^{I}_2 &= \Big(
    \sqrt{m_1}\,\{(\vec{R}_1 \cdot \vec{X}_3 ) \vec{X}_{1} - (\vec{R}_1 \cdot \vec{X}_1 ) \vec{X}_{3}\},
    \dots,
    \sqrt{m_N}\,\{(\vec{R}_N \cdot \vec{X}_3 ) \vec{X}_{1} - (\vec{R}_N \cdot \vec{X}_1 ) \vec{X}_{3}\}
    \Big), \\
    \vec{\mathcal{R}}^{I}_3 &= \Big(
    \sqrt{m_1}\,\{(\vec{R}_1 \cdot \vec{X}_1 ) \vec{X}_{2} - (\vec{R}_1 \cdot \vec{X}_2 ) \vec{X}_{1}\},
    \dots,
    \sqrt{m_N}\,\{(\vec{R}_N \cdot \vec{X}_1 ) \vec{X}_{2} - (\vec{R}_N \cdot \vec{X}_2 ) \vec{X}_{1}\}
    \Big). \nonumber
\end{align}
Here, each curly bracket in $\vec{\mathcal{R}}^{I}_j$, for atom $i=1,...,N$, represents the double vector product $\vec{R}_i \times (\vec{X}_k \times \vec{X}_l)$, with $(j,k,l)$ a cyclic permutation of $(1,2,3)$. Because the origin is placed at the center of mass and the rotations are taken about the principal axes, all translational and rotational vectors are mutually orthogonal.
%For an orthonormal right-handed basis, this is equivalent to $\vec{R}_i \times \vec{X}_j$, which corresponds to the negative displacement of atom $i$ under an infinitesimal rotation of the molecule about the principal axis $\vec{X}_j$. % (CHECK THIS LATER)

Starting from the equilibrium geometry $\vec{R}_{I}$ of the reference electronic state (neutral ground state in our simulations), we compute the $3N-6$ vibrational normal modes of the molecule using the standard capabilities of the Q-Chem software package~\cite{epifanovsky2021}, which provides them as mass-unweighted Cartesian displacement vectors. We collect these vectors as the columns of the $3N\times(3N-6)$ matrix $\tilde{\mathbf{N}}_I$. In mass-unweighted Cartesian coordinates, these vectors are generally not orthogonal. Therefore, we transform them to mass-weighted coordinates and combine with the three translational and three rotational vectors, thereby constructing a complete set of $3N$ mass-weighted Cartesian displacement vectors:
\begin{equation}
\label{eq:N_GS}
    \mathbf{N}_I = \{ 
        \mathbf{M}^{1/2}\, \tilde{\mathbf{N}}_I, 
        \vec{\mathcal{T}}_1,\vec{\mathcal{T}}_2,\vec{\mathcal{T}}_3,
        \vec{\mathcal{R}}^{I}_1,\vec{\mathcal{R}}^{I}_2,\vec{\mathcal{R}}^{I}_3
    \},
\end{equation}
where $\mathbf{M}$ is the $3N\times3N$ diagonal matrix containing the mass $m_i$ of each atom repeated for its three Cartesian components. Hence, the generated basis form an orthonormal set of the full $3N$-dimensional space.

We introduce a $3N$-dimensional vector $\vec{Q}_I$, whose components specify the amplitudes of the corresponding displacements along vectors of $\mathbf{N}_I$. An arbitrary displacement of the nuclei from a reference geometry $\vec{R}_{I}$ within the space spanned by $\mathbf{N}_I$ can be written as
\begin{equation}
    \vec{R} = \vec{R}_I + \mathbf{M}^{-1/2} \mathbf{N}_I \vec{Q}_I.
\end{equation}
This coordinate representation provide a convenient basis for constructing the normal modes of a different electronic state $J$, for which an analytical calculation of the normal modes may not generally be available.

To obtain the normal modes of an electronic state $J$, we first determine its equilibrium geometry $\vec{R}_J$ and then evaluate the $3N\times3N$ Hessian matrix $\mathbf{H}^I_J$ using the vectors of $\mathbf{N}_I$ as a basis. The elements of the Hessian are
\begin{equation}
\label{eq:H_N}
    \left[\mathbf{H}^{I}_{J}\right]_{kl} = \left.\frac{\partial^2 V_J}{\partial Q_{I,k}\,\partial Q_{I,l}}\right|_{\vec{R}=\vec{R}_J}, \qquad k,l=1,\dots,3N,
\end{equation}
where $V_J$ is the PES of the state $J$. All elements of the Hessian, including those associated with the translational and rotational vectors, are computed explicitly. This is essential, because the rotational vectors $\vec{\mathcal{R}}^{I}_j$, contributing to $\mathbf{N}_I$, describe rotations of the molecule at the geometry $\vec{R}_I$ and do not correspond to pure rotations at the geometry $\vec{R}_J$. Displacements along them therefore change the internal geometry of the molecule and, consequently, its energy. The Hessian elements are evaluated numerically from single-point energies computed at the geometries $\vec{R} = \vec{R}_J + \mathbf{M}^{-1/2}\mathbf{N}_I\,\vec{\delta}$, which are displaced from $\vec{R}_J$ along the vectors of $\mathbf{N}_I$ by the amounts collected in the $3N$-dimensional vector $\vec{\delta}$. The diagonal elements are obtained from least-squares polynomial fits to the energies computed at several displacements along each coordinate $Q_{I,k}$, whereas the off-diagonal elements are obtained by central finite differences,
\begin{equation}
    \left[\mathbf{H}^{I}_{J}\right]_{kl} \approx \frac{V_J(\delta_k,\delta_l)-V_J(\delta_k,-\delta_l)-V_J(-\delta_k,\delta_l)+V_J(-\delta_k,-\delta_l)}{4\,\delta_k\,\delta_l},
\end{equation}
where $V_J(\pm\delta_k,\pm\delta_l)$ is the energy at the geometry displaced by $\pm\delta_k$ along $Q_{I,k}$ and by $\pm\delta_l$ along $Q_{I,l}$, with all other components of $\vec{\delta}$ set to zero. For the vibrational normal modes, the step sizes $\delta_k$ are chosen according to their frequencies in the reference state, so that the displacements along all modes probe comparable energy ranges.

The resulting Hessian, which contains the full information on the curvature of the PES of the state $J$ at $\vec{R}_J$, is then transformed to mass-weighted Cartesian coordinates,
\begin{equation}
\label{eq:H_MWC}
    \mathbf{H}_{J}^\text{MWC} = \mathbf{N}_I\,\mathbf{H}^{I}_{J}\,\mathbf{N}_I^{T}.
\end{equation}
The advantage of obtaining $\mathbf{H}_{J}^\text{MWC}$ in this way, rather than by direct numerical differentiation with respect to the Cartesian coordinates of the individual atoms, is a substantially improved numerical stability and accuracy of the procedure. The displacements along the vectors of $\mathbf{N}_I$ are collective, mass-balanced motions of all atoms, and their step sizes are adapted to the curvature of the PES along each mode. This balances the displacements of light and heavy atoms and provides a much more accurate approximation to the true analytical Hessian.

To extract the normal modes of state $J$ from $\mathbf{H}_{J}^\text{MWC}$, we first project out the rotational and translation degrees of freedom from this Hessian. We compute the rotational vectors $\vec{\mathcal{R}}^{J}_j$ at the equilibrium geometry $\vec{R}_J$ using Eqs.~(\ref{eq:rot}), combine them with the translational vectors $\vec{\mathcal{T}}_j$, and then use the Gram--Schmidt orthogonalization procedure to obtain the $3N\times(3N-6)$ matrix $\mathbf{U}_J$ which span the space of internal vibrational displacements of the molecule at $\vec{R}_J$ geometry. Projecting the Hessian onto this space,
\begin{equation}
\label{eq:H_int}
    \mathbf{H}_{J}^\text{int} = \mathbf{U}_J^{T}\,\mathbf{H}_{J}^\text{MWC}\,\mathbf{U}_J,
\end{equation}
yields the $(3N-6)\times(3N-6)$ Hessian of the state $J$ that is free of translational and rotational contributions. Its diagonalization,
\begin{equation}
\label{eq:diag}
    \mathbf{L}_J^{T}\,\mathbf{H}_{J}^\text{int}\,\mathbf{L}_J = \boldsymbol{\Lambda}_J,
\end{equation}
gives the eigenvalues $\lambda_{J,k}$, collected in the diagonal matrix $\boldsymbol{\Lambda}_J$, and the eigenvectors, collected in the matrix $\mathbf{L}_J$ and expressed in the basis $\mathbf{U}_J$. The vibrational normal modes of the state $J$ in mass-weighted coordinates are given by the columns of $\mathbf{U}_J\mathbf{L}_J$ matrix. The corresponding harmonic frequencies follow from the eigenvalues as $\omega_{J,k}=\sqrt{\lambda_{J,k}}$, or, in wavenumbers, $\tilde{\nu}_{J,k}=\sqrt{\lambda_{J,k}}/(2\pi c)$, where $c$ is the speed of light in vacuum.

\begin{table}[htbp]
\caption{Harmonic vibrational frequencies $\tilde{\nu}$ and equilibrium bond lengths ClCN in the neutral ground state (GS), the valence-ionized states $\tilde{X}\,^2\Pi$ and $\tilde{B}\,^2\Pi$, and the core-ionized states C$_{1s}^{-1}$ and N$_{1s}^{-1}$. The bending mode is doubly degenerate.}
\label{tab:freqs}
\begin{ruledtabular}
\begin{tabular}{lccccc}
 & \multicolumn{3}{c}{$\tilde{\nu}$ [cm$^{-1}$]} & \multicolumn{2}{c}{Bond lengths [\AA]} \\
\cline{2-4}\cline{5-6}
State & Asym.\ stretch & Sym.\ stretch & Bending & Cl--C & C$\equiv$N \\
\hline
GS                      & 2290.98 & 743.55 & 439.13 & 1.66 & 1.17 \\
$\tilde{X}\,^2\Pi$      & 2040.92 & 827.37 & 387.27 & 1.59 & 1.21 \\
$\tilde{B}\,^2\Pi$      & 2245.98 & 581.54 & 369.24 & 1.79 & 1.20 \\
C$_{1s}^{-1}$           & 2464.44 & 785.16 & 475.27 & 1.63 & 1.14 \\
N$_{1s}^{-1}$           & 2521.51 & 849.82 & 577.68 & 1.59 & 1.14 \\
\end{tabular}
\end{ruledtabular}
\end{table}

Using the neutral ground state as a source of the reference normal modes, we numerically computed the normal modes and the corresponding harmonic vibrational frequencies of the valence-, $\tilde{X}\,^2\Pi$ and $\tilde{B}\,^2\Pi$, and the core-, C$_{1s}^{-1}$ and N$_{1s}^{-1}$, ionized states of the system. The obtained frequencies, together with the equilibrium bond lengths of all states, are listed in Table~\ref{tab:freqs}. In the table, the normal modes of each state are labeled according to their dominant character as the asymmetric stretching, symmetric stretching, and doubly degenerate bending modes. As one can see, the obtained modes of the different electronic states differ in their curvatures, reflected in the vibrational frequencies, and in the positions of their minima, reflected in the equilibrium bond lengths. In particular, ionization changes both bond lengths and, thus, displaces the minima of the cationic PESs along the stretching coordinates, whereas all states remain linear, so that their minima are not displaced along the bending coordinates (see Fig.~2 of the Letter). Furthermore, as we discuss in Sec.~\ref{sec:comp_scheme}, the relative orientations of the normal modes associated with different electronic states may also differ and must therefore be properly accounted for to ensure accurate simulations of the electron-nuclear dynamics and the corresponding ATAS signals. 

\section{Vibrational states and Franck--Condon factors}
\label{sec:comp_scheme}

Within the harmonic approximation, PES of each electronic state $I$ is fully determined by its equilibrium geometry $\vec{R}_I$, the adiabatic energy $E_I$ at this geometry, and the normal modes and frequencies $\omega_{I,k}$. The vibrational states $\ket{\chi_{\nu}^{I}}$ of this electronic state are simple products of one-dimensional harmonic oscillator eigenfunctions along the normal coordinates $Q_{I,k}$ of the state $I$, with energies
\begin{equation}
\label{eq:vib_energies}
    \epsilon_{\nu}^{I} = E_I + \sum_{k=1}^{3N-6}\omega_{I,k}\left(\nu_k+\frac{1}{2}\right),
\end{equation}
where $\nu=(\nu_1,\dots,\nu_{3N-6})$ collects the vibrational quantum numbers of the individual modes. 

While the vibrational wavefunctions, $\ket{\chi_{\nu}^{I}}$, of a given electronic state $I$ are readily accessible, relating them to the corresponding quantities of another electronic state $J$ requires careful consideration of the relative orientations of their vibrational normal modes. The normal coordinates of two electronic states $I$ and $J$ are related by the Duschinsky transformation~\cite{duschinsky1937},
\begin{equation}
\label{eq:dusch}
    \vec{Q}_{I} = \mathbf{S}_{IJ}\,\vec{Q}_{J} + \vec{D}_{IJ},
\end{equation}
where the Duschinsky matrix $\mathbf{S}_{IJ}$ is the overlap matrix of the mass-weighted vibrational normal modes of the two states and $\vec{D}_{IJ}$ is the displacement of their equilibrium geometries expressed in the normal coordinates of the state $I$. For ClCN, the linear symmetry of all electronic states prevents the mixing of the bending modes with the stretching modes, so that the Duschinsky rotation can only mix the two stretching modes.

The Franck--Condon overlap integrals $\braket{\chi_{\mu}^{I}}{\chi_{\nu}^{J}}$ between the vibrational states of different electronic states were computed with a modified version of the ezFCF code~\cite{gozem2022}. ezFCF evaluates the multidimensional Franck--Condon integrals between harmonic vibrational wavefunctions analytically, either including the Duschinsky mixing of the normal modes or within the parallel-mode approximation, in which $\mathbf{S}_{IJ}$ is replaced by the unit matrix and the integrals factorize into products of one-dimensional overlaps. Our modifications allow us to restrict the calculations to selected lists of initial and target vibrational states, to discard transitions with negligible Franck--Condon factors, and to pass the results directly to the calculation of the electronic coherences and the ATAS spectra.

Starting from the vibrational ground state $\ket{\chi_0^{\text{GS}}}$ of the neutral molecule, we computed the coefficients $c_{\nu}^{J}=\braket{\chi_{\nu}^{J}}{\chi_0^{\text{GS}}}$ of the initial nuclear wave packets created upon ionization in the $J \in \{\tilde{X}\,^2\Pi, \tilde{B}\,^2\Pi\}$ states. The stretching modes of these cationic states are noticeably rotated with respect to those of the neutral ground state, i.e., the Duschinsky matrix $\mathbf{S}_{J,\text{GS}}$ deviates substantially from the unit matrix. Therefore, the Duschinsky rotation was fully taken into account in these calculations. The vibrational states of the cation, including combination bands, were generated up to a maximum number of vibrational quanta sufficient to converge the norm of the wave packets, and the states with $|c_{\nu}^{J}|^2$ below a small threshold were discarded. The obtained states form the vibronic basis for representing the electron-nuclear wave packet of the molecule.

We then computed the Franck--Condon overlaps $\braket{\chi_{\nu}^{\tilde{X}}}{\chi_{\nu'}^{\tilde{B}}}$ between all populated vibrational states of the $\tilde{X}\,^2\Pi$ and $\tilde{B}\,^2\Pi$ states, again including the Duschinsky rotations. These overlaps determine the coherence between the two nuclear wave packets $\ket{\chi_{\tilde{X}}(t)}$ and $\ket{\chi_{\tilde{B}}(t)}$ of the corresponding cationic states [Fig.~3(a) of the Letter],
\begin{equation}
\label{eq:coherence}
    \braket{\chi_{\tilde{X}}(t)}{\chi_{\tilde{B}}(t)} = \sum_{\nu,\nu'} \left(c_{\nu}^{\tilde{X}}\right)^{*} c_{\nu'}^{\tilde{B}}\, \braket{\chi_{\nu}^{\tilde{X}}}{\chi_{\nu'}^{\tilde{B}}}\, e^{i\left(\epsilon_{\nu}^{\tilde{X}}-\epsilon_{\nu'}^{\tilde{B}}\right)t}.
\end{equation}
Although this quantity does not directly contribute to the ATAS signal [see Eq.~(1) in the Letter], it provides valuable insight into the coupled electron-nuclear dynamics in the molecule and facilitates the interpretation of the spectra.

We also computed the Franck--Condon overlaps $\braket{\chi_{\mu}^{F}}{\chi_{\nu}^{J}}$ between the populated vibrational states of the $\tilde{X}\,^2\Pi$ and $\tilde{B}\,^2\Pi$ cationic states and the vibrational states of the core-ionized states $F \in \{\text{C}_{1s}^{-1},\text{N}_{1s}^{-1}\}$. In contrast to the neutral ground state, the normal modes of the valence- and core-ionized states are nearly parallel to each other, i.e., the corresponding Duschinsky matrices $\mathbf{S}_{FJ}$ are close to the unit matrix. Therefore, these overlaps were computed within the parallel-mode approximation, which allowed us to include a large number of vibrational states of the core-ionized states. Combined with the electronic transition dipole moments $d_{FJ}$ listed in Table~\ref{tab:dipoles}, these overlaps yield the vibronic transition dipole moments $d_{fj}=d_{FJ}\braket{\chi_{\mu}^{F}}{\chi_{\nu}^{J}}$ that enter the ATAS cross section [see Eq.~(1) in the Letter].

\section{Frequency analysis of the ATAS signals}
\label{sec:spectra}

One of the advantages of the spectral formulation of ATAS is that it provides a fully analytical expression for the time- and energy-resolved absorption signal [see Eq.~(1) in the main text]. The resulting expression is sufficiently simple to also allow for an analytical evaluation of its Fourier transform with respect to time, providing direct access to the frequency components underlying the ATAS signal. Assuming that the expansion coefficients $c_k$ and $c_j$, as well as the transition dipole matrix elements $d_{kf} = \bra{\psi_k} \hat{d} \ket{\psi_f}$ and $d_{fj} = \bra{\psi_f} \hat{d} \ket{\psi_j}$, are all real, the Fourier-transformed cross section takes the form
\begin{equation}
\label{ftSigma}
\begin{split}
    \sigma (\omega, \omega')
    = 
    &
    \frac{4 \pi \omega}{c}
    \sum_{k,j \neq k} c_k c_j
    \sum_{f} d_{kf} d_{fj}
    \\
    &
    \Bigg[
    \pi
    \{
    \delta(\omega'-(\epsilon_k-\epsilon_j)) + \delta(\omega' + (\epsilon_k-\epsilon_j))
    \} \\
    & \times
    \left(
    \frac{  \Gamma / 2 }{ (\epsilon_f - \epsilon_k - \omega)^2 + \Gamma^2 / 4} 
    -
    \frac{ \Gamma / 2 }{ (\epsilon_f - \epsilon_j + \omega)^2 + \Gamma^2 / 4} 
    \right) \\
    & +
    \frac{\pi}{i}
    \{
    \delta(\omega'-(\epsilon_k-\epsilon_j)) - \delta(\omega' + (\epsilon_k-\epsilon_j))
    \} \\
    & \times
    \left(
    \frac{(\epsilon_f - \epsilon_k - \omega)  }{ (\epsilon_f - \epsilon_k - \omega)^2 + \Gamma^2 / 4}
    + 
    \frac{(\epsilon_f - \epsilon_j + \omega)  }{ (\epsilon_f - \epsilon_j + \omega)^2 + \Gamma^2 / 4}
    \right)
    \Bigg],
\end{split}
\end{equation}
where $\omega'$ is the frequency variable conjugate to the time delay $\tau$.

%This has been plotted for both probe states in Figures ~\ref{fig:ftSpectraN1s} \& ~\ref{fig:ftSpectraC1s}. The fourier transform is split into two primary oscillation frequencies, one that corresponds to electronic oscillation time scales ($T \sim$ 1-2 fs $\Leftrightarrow E \sim$ 2-4 eV) and one that corresponds to vibrational oscillation time scales ($T>2$ fs $\Leftrightarrow E < 2$ eV). The vibrational oscillations are defined by only a few frequencies, while the electronic oscillations occur at a broad swath of frequencies spanning a few eV. The Fourier transforms were all convoluted with a gaussian of width 45 meV.

\begin{figure*}[htbp]
    \includegraphics[width=\linewidth,]{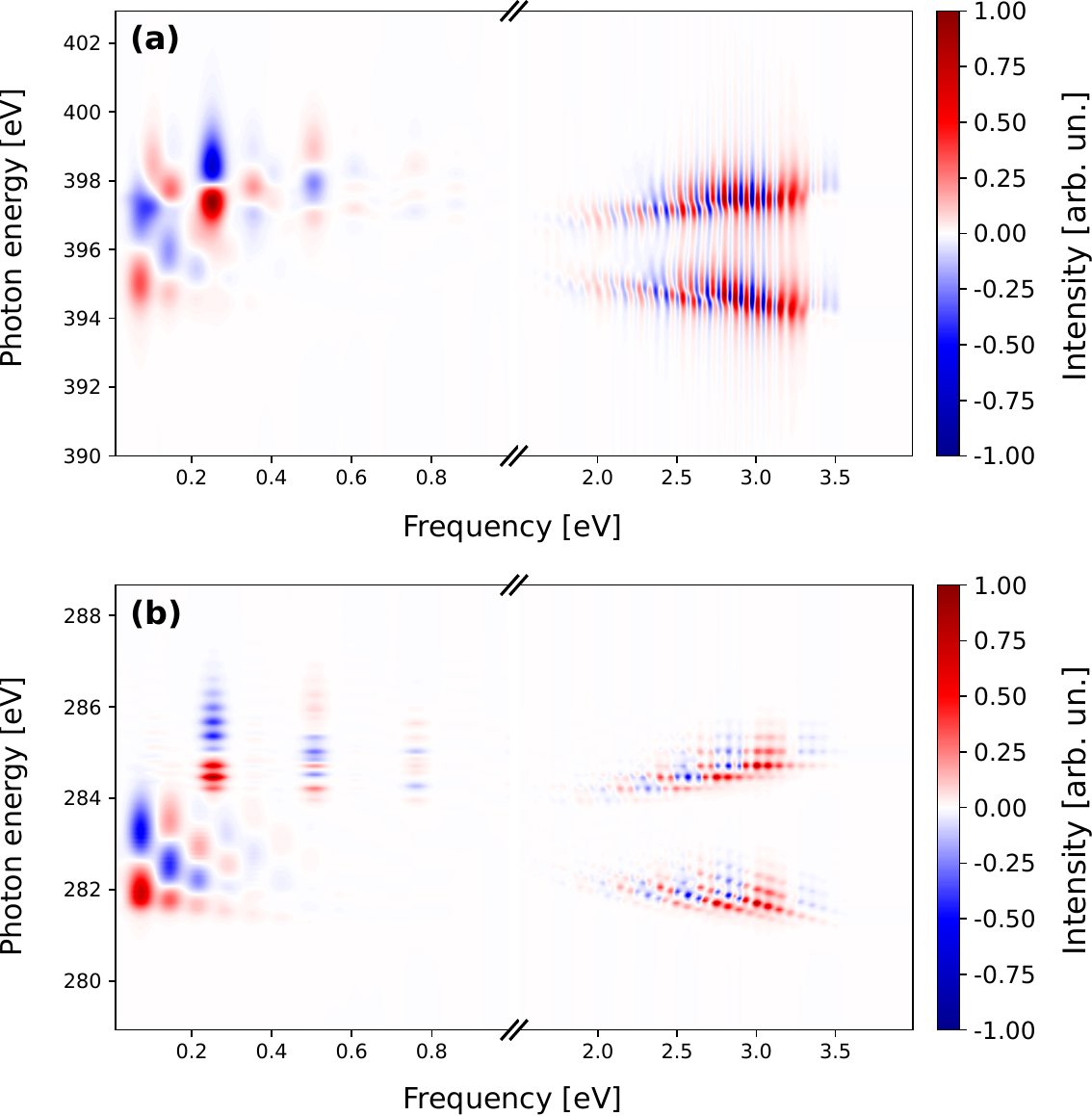}
    \caption{Real part of the Fourier transform of the ATAS signal with respect to the time delay, $\sigma(\omega,\omega')$ [Eq.~(\ref{ftSigma})], for (a)~the N$_{1s}^{-1}$ and (b)~the C$_{1s}^{-1}$ energy regions. Low frequencies ($\omega' < 1$~eV) correspond to vibrational coherences within the $\tilde{X}\,^2\Pi$ and $\tilde{B}\,^2\Pi$ states, and high frequencies ($\omega' \approx 2$--$3.5$~eV) to electronic coherences between them.}
    \label{fig:ftSpectra}
\end{figure*}

% \begin{figure*}[htbp]
%     \includegraphics[width=\linewidth,]{ftSpectraC1s.pdf}
%     \caption{ Real part of the fourier transform over time delay of the $C_{1s}^{-1}$ transient absorption spectra.}
%     \label{fig:ftSpectraC1s}
% \end{figure*}

The real parts of $\sigma(\omega,\omega')$ computed for the N$_{1s}^{-1}$ and C$_{1s}^{-1}$ final states are shown in Figs.~\ref{fig:ftSpectra}(a) and~\ref{fig:ftSpectra}(b), respectively. Only the first term of Eq.~(\ref{ftSigma}) contributes to the real part. The plotted maps are therefore composed of Lorentzian absorption lines centered at photon energies $\omega = \epsilon_f - \epsilon_k$, each weighted by the amplitude of the coherence between the states $\ket{\psi_k}$ and $\ket{\psi_j}$ that oscillates at the frequency $\omega' = |\epsilon_k - \epsilon_j|$. For plotting, the $\delta$-functions were broadened by Gaussians of width 45~meV. In both cases, the signal separates into two well-distinguished frequency regions: a low-frequency region, $\omega' < 1$~eV ($T > 4$~fs), originating from coherences between vibrational levels of the same electronic state, and a high-frequency region, $2 < \omega' < 3.5$~eV ($T \approx 1.2$--$2$~fs), originating from coherences between vibronic levels belonging to different electronic states, $\tilde{X}\,^2\Pi$ and $\tilde{B}\,^2\Pi$.

The vibrational region is dominated by only a few discrete frequencies. The most intense component, at $\omega' \approx 0.25$~eV, corresponds to the 16.3~fs period of the asymmetric stretching mode, while the component at $\omega' \approx 0.07$~eV corresponds to the 57.4~fs period of the symmetric stretching mode, both discussed in the main text (see also Table~\ref{tab:freqs}). Weaker components are also visible at integer multiples of these frequencies, namely at $\omega' \approx 0.5$ and $0.75$~eV and at $\omega' \approx 0.14$ and $0.21$~eV. They stem from coherences between vibrational levels that differ by two or three quanta of the corresponding mode, which are populated owing to the considerable displacement of the cationic PESs relative to the minimum of the neutral ground state. Consistent with the analysis presented in the main text, the asymmetric-stretching component is located predominantly at the upper absorption lines (around 397--399~eV for N$_{1s}^{-1}$ and 284--286~eV for C$_{1s}^{-1}$), associated with transitions from the $\tilde{X}\,^2\Pi$ state. In contrast, the symmetric-stretching components dominate the lower absorption lines associated with transitions from the $\tilde{B}\,^2\Pi$ state, most clearly seen for the C$_{1s}^{-1}$ final state. Along the photon-energy axis, each vibrational frequency component exhibits alternating positive and negative lobes, which reflect the periodic shift of the central positions of the absorption lines at the corresponding vibrational frequency.

The electronic region, in contrast, forms a broad band spanning about 1.5~eV, with its maximum intensity around $\omega' \approx 3$~eV. This band would collapse to a single frequency, given by the $\tilde{X}\,^2\Pi$--$\tilde{B}\,^2\Pi$ energy gap, in a purely electronic description. Here it is broad because the initial wave packet populates a large number of vibrational levels in both electronic states, and every pair of these levels contributes its own beating frequency. The band splits into two branches, located at the absorption lines from the $\tilde{X}\,^2\Pi$ (upper) and $\tilde{B}\,^2\Pi$ (lower) states, each resolved into a comb of individual peaks. The comb is particularly clear for the C$_{1s}^{-1}$ final state [Fig.~\ref{fig:ftSpectra}(b)]. The two branches are tilted in opposite directions: as $\omega'$ increases, the upper branch moves to higher and the lower branch to lower photon energies. This structure follows directly from Eq.~(\ref{ftSigma}). For a pair of levels $k \in \tilde{X}\,^2\Pi$ and $j \in \tilde{B}\,^2\Pi$, the oscillation frequency is $\omega' = \epsilon_j - \epsilon_k$. The corresponding absorption lines appear at $\omega = \epsilon_f - \epsilon_k$ and $\omega = \epsilon_f - \epsilon_j$, since the double sum runs over both orderings of $k$ and $j$. Coherences with larger $\omega'$ thus involve lower-lying $\tilde{X}\,^2\Pi$ or higher-lying $\tilde{B}\,^2\Pi$ vibrational levels, whose absorption lines are shifted to higher and lower photon energies, respectively.

\section{Influence of final-state lifetimes on the spectra}
\label{sec:lifetime}

\begin{figure*}[t]
    \centering
    \includegraphics[width=\linewidth]{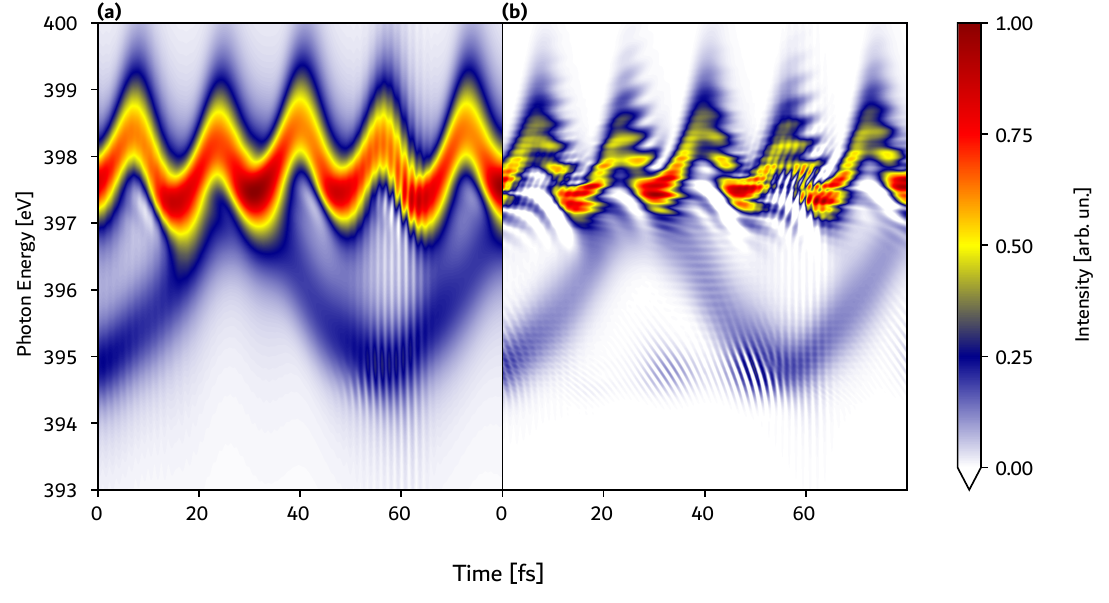}
    \caption{Transient absorption spectra of ClCN probing to the core-ionized N$_{1s}^{-1}$ state. Panel (a) shows the transient absorption with a physically accurate lifetime parameter ($\tau = 6.3$~fs, $\Gamma = 656$~meV), while panel (b) shows the transient absorption assuming a longer lifetime ($\tau = 41.3$~fs, $\Gamma = 100$~meV).} 
    \label{fig:spectraN1sLowG}
\end{figure*}

Varying the lifetime of the N$_{1s}^{-1}$ state, as plotted in Fig.~\ref{fig:spectraN1sLowG}, reveals an interesting aspect of the ATAS physics, which is that the interference patterns are much more pronounced when the N$_{1s}^{-1}$ state has a longer lifetime. This is seen both at early time delays before 10~fs and also at the recoherence time around 50~fs. In both cases, the interference pattern is different across the vibrationally resolved transition via the phase of the oscillatory pattern, forming a fringe which appears ``tilted.'' 
Thus, when a physically accurate lifetime is used and the bandwidth of the transition increased, the spectra appears as several close lying out of phase oscillatory absorption signals whose widths overlap, smearing the signal so that it no longer looks oscillatory.
It is a repercussion of the Franck--Condon factors between the $\tilde{X}$ $^2\Pi$/$\tilde{B}$ $^2\Pi$ states and N$_{1s}^{-1}$ state that the phase of the vibrational transitions are mostly out of phase in the spectrogram. Due to the different geometry/normal modes of the C$_{1s}^{-1}$ probe state relative to the $\tilde{X}$ $^2\Pi$/$\tilde{B}$ $^2\Pi$ states, the Franck--Condon factors allow for the initial electronic interference beatings to be in phase across the vibrationally resolved transitions at early times, enhancing the signature of electronic interferences.

Another interesting thing seen from comparing the spectra of N$_{1s}^{-1}$ using a longer lifetime to the spectra of N$_{1s}^{-1}$ using a physically accurate lifetime parameter is that the longer lifetime spectra clearly shows the phase shifting in time across the vibrationally resolved transitions. Examining the time delay of 50--60 fs, the phase of transitions in the lower line of the spectrogram shifts such that they become more in phase at about 55~fs, and as such exhibit interference patterns in the spectra without introducing unphysical lifetime parameters.
The time-dependent phase shifts between vibrational transitions are not unexpected. Examining the Fourier transform of the spectrograms in Figs.~\ref{fig:ftSpectra}(a) and~\ref{fig:ftSpectra}(b), it is seen that the electronic interference patterns happen on time scales that span a few eV and are different depending on the exact photon energy in consideration. So each vibrationally resolved transition will oscillate on slightly different time scales, causing the phase between each transition to change in time. This concept is partially independent of electronic coherence as well since the strongest interference patterns of the N$_{1s}^{-1}$ spectrogram happen at around 60~fs, though the electronic coherence is only about half of the initial coherence at the initial time.

\section{Comparison with ATAS neglecting nuclear motion in the final states}
\label{sec:ATAS_initial_only}

To illustrate the importance of accounting for the vibrational structure of the final electronic states, we present here absorption spectra calculated for the same initial superposition of equally populated $\tilde{X}$ $^2 \Pi$ and $\tilde{B}$ $^2 \Pi$ states, probing transitions to the $\text{C}_{1s}^{-1}$ or $\text{N}_{1s}^{-1}$ final states while neglecting their vibrational structure. The simplified version of the transient absorption response, as considered in Ref.~\cite{golubev2021}, is given by 
\begin{widetext}
\begin{equation}
\label{eq:cross_section}
\begin{split}
    \sigma(\omega,\tau) = & \frac{4 \pi \omega}{c} \text{Im} 
        \sum_K \sum_J \langle \chi_K (\tau) | \chi_J (\tau) \rangle \\
        & \times \sum_F d_{KF} d_{FJ}
        \left(
            \frac{1}{\tilde{E}_F - E_K - \omega} + \frac{1}{\tilde{E}_F^* - E_J + \omega}
        \right),
\end{split}
\end{equation}
\end{widetext}
where $E_K$, $E_J$, and $E_F$ denote the purely electronic energies of states $K$, $J$, and $F$, respectively, which are coupled through the electronic transition dipole moments $d_{KF}$ and $d_{FJ}$, and the quantity $\langle \chi_K(\tau) | \chi_J(\tau) \rangle$ represents the electronic coherence between states $K$ and $J$ [see Eq.~(\ref{eq:coherence})].

\begin{figure*}[htpb]
    \centering
    \includegraphics[width=\linewidth]{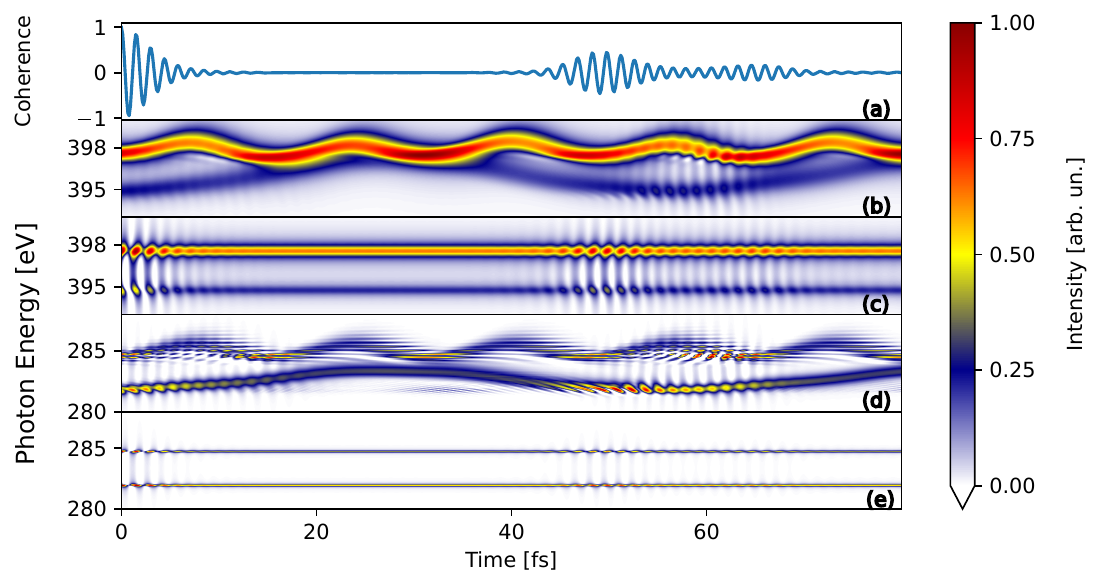}
    \caption{Comparison of ATAS signals calculated with and without accounting for nuclear motion in the final electronic states. Panel (a) shows the electronic coherence. Panels (b) and (c) show the transient absorption spectra of ClCN probed at the N$_{1s}^{-1}$ edge, with vibrational resolution included and neglected in the final state, respectively. Panels (d) and (e) show the corresponding spectra at the C$_{1s}^{-1}$ edge.}
    \label{fig:spectraNoVib}
\end{figure*}

Figure~\ref{fig:spectraNoVib} compares the ATAS signals calculated with and without accounting for nuclear motion in the final electronic states. When the vibrational structure of the final states is neglected [Figs.~\ref{fig:spectraNoVib}(c) and~\ref{fig:spectraNoVib}(e)], the absorption lines remain at fixed photon energies, and the only time dependence stems from the electronic beatings, which directly replicate the electronic coherence shown in Fig.~\ref{fig:spectraNoVib}(a) for both final states. In contrast, the vibrationally resolved spectra [Figs.~\ref{fig:spectraNoVib}(b) and~\ref{fig:spectraNoVib}(d)] reveal the nuclear motion through the shifts of the absorption lines, while the electronic beatings vary across the lines and depend on the final state. In particular, the beatings in the N$_{1s}^{-1}$ energy region are almost absent at early times, when the electronic coherence is the strongest, and become noticeable only after approximately 50~fs. These differences arise from the Franck--Condon factors, which determine the amplitude and phase of the beating associated with each vibrational level of the final state (see Sec.~\ref{sec:comp_scheme}) and are absent in Eq.~(\ref{eq:cross_section}).

\bibliography{ATAS_vib_references.bib}